\documentclass{fairmeta}

\usepackage{amsmath,amssymb}
\usepackage{booktabs}
\usepackage{enumitem}
\usepackage{makecell}
\usepackage[numbers,sort&compress]{natbib}
\usepackage{url}
\usepackage{threeparttable}
\usepackage{makecell}

\usepackage[table]{xcolor}
\usepackage{arydshln}

\usepackage{bm}
\usepackage{colortbl}

\newtcolorbox{mybox}{colframe = black!10!black}
\newcommand{\best}[1]{\textbf{#1}}
\newcommand{\second}[1]{\underline{#1}}

\definecolor{headergray}{HTML}{E9EDF2}
\definecolor{groupgray}{HTML}{F7F8FA}
\definecolor{uniorange}{HTML}{FFF1E6}
\definecolor{rulegray}{HTML}{AAB2BD}
\usepackage{tikz}

\title{UniMixer-V2: Co-Scaling Feature Interaction and Sequence Modeling in Recommenders}

\author[1]{Mingming Ha}
\author[1]{Jianxi Feng}
\author[1,\dag]{Linxun Chen}
\author[1]{Lei Liang}
\author[1]{Guanchen Wang}
\author[1]{Zhaojie Liu}
\author[1]{BaoLin Ye}
\author[1]{Xiao Liang}
\author[1]{Yanan Niu}
\author[1]{Han Li}
\author[1]{Wenwu Ou}

\affiliation[1]{Kuaishou Technology, Beijing, China}

\abstract{Ranking models in recommender systems have long been developed along two major directions: feature interaction and sequence modeling. However, they have largely developed independently. This separation makes their joint optimization difficult. The feature interaction module cannot directly perceive the sequence modeling process. Meanwhile, the preceding sequence modeling module may not align with the subsequent feature interactions, which hinders the co-scaling of sequential behaviors and non-sequential features. In this work, using the advantages of UniMixer’s unified theoretical framework, we propose \textbf{UniMixer-V2}, which includes a normalized UniMixer (\textbf{nUniMixer}) framework to relax the constraints on the global and local mixing matrices, a \textbf{nUniMixer-Seq} architecture to achieve the co-scaling of the feature interaction and sequence modeling within a single module, and a \textbf{UI-nUniMixer-Seq} to share the user-side computation. UniMixer-V2 achieves substantial improvements in both scaling efficiency and performance, where a Dual-Axis Heterogeneous Mixer (\textbf{DAHM}) module is developed to achieve global element-wise feature mixing. Compared with nUniMixer-Seq,
UI-nUniMixer-Seq achieves \textbf{45\%} higher Queries Per Second (QPS) per machine during online inference serving. Extensive offline and online experiments across diverse tasks and application scenarios demonstrate the superior scalability of UniMixer-V2. In the advertising delivery scenario on Kuaishou, nUniMixer achieves cumulative active days \best{+4.775\%} without requiring additional GPUs for inference, and in the push notification scenario, nUniMixer-Seq achieves daily active users (DAU) \best{+0.063\%} with inference resource consumption increasing by only 9\%, respectively.
}
\date{December 17, 2026}
\metadata[Email]{\email{\{hamingming,fengjianxi,chenxi36,lianglei03,wangguanchen,zhaotianxing,yebaolin,liangxiao, niuyanan,lihan08,luocheng10\}@kuaishou.com}}

\begin{document}
\thispagestyle{firstheader}
\AddToHookNext{shipout/foreground}{%
\begin{tikzpicture}[remember picture,overlay]
\node[anchor=south west,inner sep=0pt,align=left]
at ([xshift=2.5cm,yshift=1cm]current page.south west)
{\rule{4cm}{0.4pt}\\[0pt]
\footnotesize \textdagger\ Corresponding author.};
\end{tikzpicture}%
}
\maketitle

\begin{figure}[ht]
\begin{center}
\centerline{\includegraphics[width=1\columnwidth]{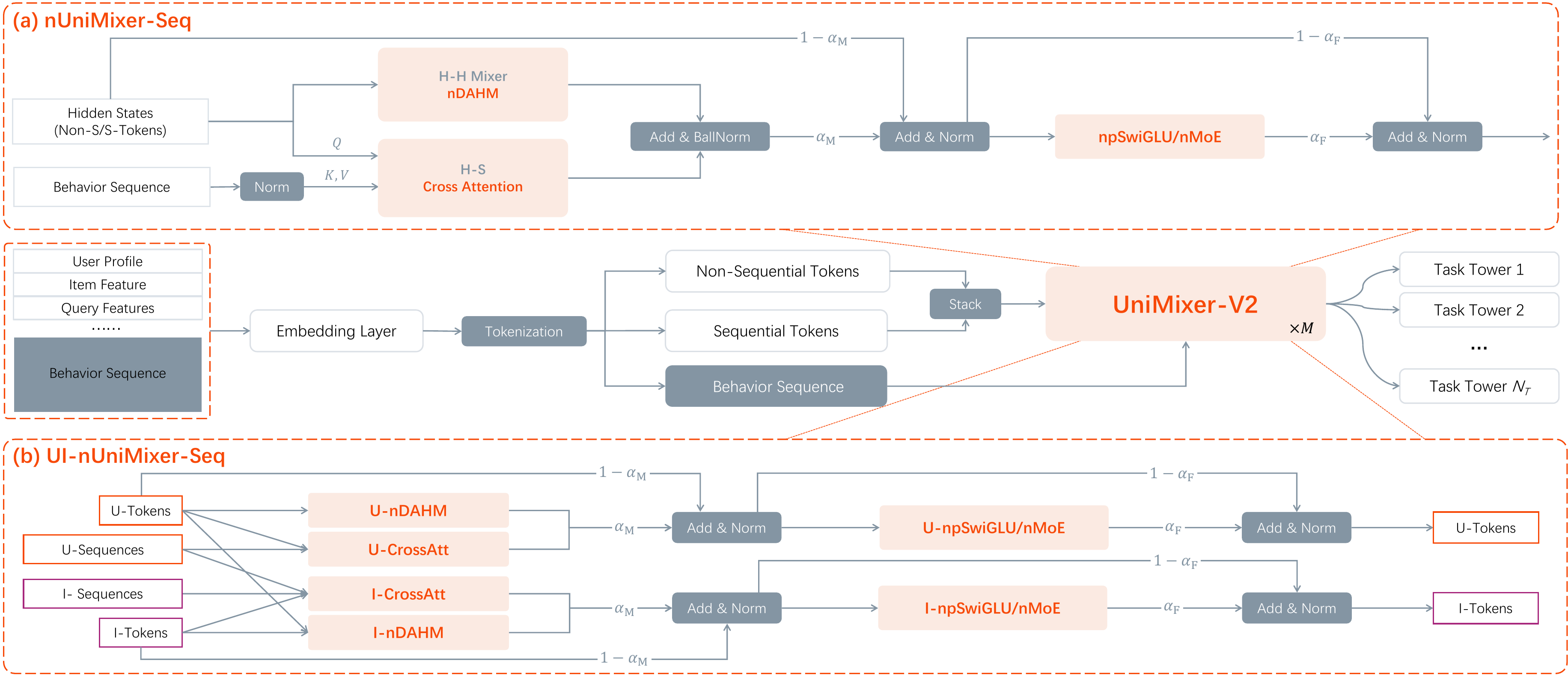}}
\caption{The UniMixer-V2 framework. (a) nUniMixer-Seq. (b) UI-nUniMixer-Seq.}
\label{nunimixer_seq_framework}
\end{center}
\end{figure}

\newpage
\begingroup
\hypersetup{linkcolor=black}
\tableofcontents
\endgroup
\newpage
\section{Introduction}

In industrial recommender systems, ranking models need to integrate user attributes, candidate items, the current context, and historical behaviors to infer a user’s interest in a candidate item. Feature interaction and sequential modeling play distinct yet closely related roles in this process. Feature interaction primarily captures combinatorial relationships among users, items, and contextual features, while sequential modeling extracts signals from historical behaviors that are relevant to the current prediction. For the same user, the historical behaviors worth attending to may vary as the candidate item or recommendation scenario changes. Therefore, a key to effectively coordinating feature interaction and sequential modeling is to establish the joint optimization of feature interaction and sequence modeling. As ranking models grow in capacity and behavioral sequences grow in length, jointly scaling these two capabilities under a limited inference budget has become an important challenge in the architectural design of recommendation ranking models.

For feature interaction, prior studies \cite{zheng2026helix,cao2026onetransv2,gui2023hiformer,yan2025scaling,yu2025hhft,zhu2025rankmixer,jiang2026tokenmixer,zhang2024wukong,hou2026kunlun} have explored various approaches, including attention mechanisms, TokenMixer, and explicit feature crosses, to capture interactions among heterogeneous features in recommender systems. In our previous work, UniMixer \cite{ha2026unimixerunifiedarchitecturescaling}, we equivalently transfer the rule-based token mixing operation into a linear projection by a permutation matrix. By exploiting its Kronecker-product structure, we generalized the intra-block and inter-block mixing rules into learnable parameters by an equivalent computational-flow optimization scheme. Compared with explicitly constructing a full mixing matrix, the equivalent Kronecker-product-based compression and computational-flow optimization substantially reduce both computational cost and memory consumption. Nevertheless, the UniMixing module in UniMixer remains constrained by its interaction structure. UniMixer performs local mixing followed by global mixing, which does not yet support global element-wise feature mixing. Moreover, to enforce doubly stochastic and sparse mixing matrices, the training procedure requires Sinkhorn–Knopp iterations and temperature annealing. To address these limitations, we propose the Dual-Axis Heterogeneous Mixer (DAHM), which enables feature elements from different tokens to mix globally. We further develop a normalized architecture, nUniMixer, to address the complicated training strategy caused by the constraints on the global and local mixing matrices. 



In this work, we propose UniMixer-V2 (nUniMixer, nUniMixer-Seq and UI-nUniMixer-Seq) and evaluate the predictive performance, scaling properties, and inference efficiency of these models on public datasets, as well as in Kuaishou’s advertising delivery and push notification scenarios.
Our main contributions can be summarized as follows: 
\begin{itemize}[leftmargin=*]
  \item We propose a global element-wise feature mixing module, namely Dual-Axis Heterogeneous Mixer (DAHM). Meanwhile, to address the problem of complicated training strategies caused by strong constraints of parameter matrices in UniMixer \cite{ha2026unimixerunifiedarchitecturescaling}, we develop the normalized UniMixer (nUniMixer), which constrains each column of the parameter matrices to the closed unit ball and applies $\ell_2$ normalization to hidden states, improving training stability and scaling efficiency.  
  \item We integrate feature interaction and sequence modeling into a unified module, termed nUniMixer-Seq, enabling joint optimization under UniMixer’s unified theoretical framework. Raw multi-behavior sequences are fed into each nUniMixer-Seq block to achieve the co-scaling of sequential behaviors and non-sequential features. 
  \item We design a user-item decoupled nUniMixer-Seq variant, i.e. User-Item Decoupled nUniMixer, for user-side computation sharing to substantially reduce the computational cost. With this operation, under a fixed inference resource budget, UI-nUniMixer-Seq achieves {45\%} higher Queries Per Second (QPS) per machine during online inference serving.
  \item Extensive offline and online experiments are performed to demonstrate the superior scalability of nUniMixer, nUniMixer-Seq, and UI-nUniMixer-Seq. nUniMixer and nUniMixer-Seq have been fully deployed and are serving the advertising delivery scenario and push notification system on Kuaishou.
\end{itemize}

\section{Background}
\label{background}
The discriminative recommendation tasks, such as rating, click-through rate (CTR) and post-click conversion rate (CVR) predictions, and so forth, which are typically formulated as a supervised learning problem. The dataset is defined as 
$\mathbb{D}=\{(\boldsymbol{X}_1, y_1),\dotsc,(\boldsymbol{X}_i, y_i),\dotsc,(\boldsymbol{X}_M, y_M)\}$, where $y_i\in\{0,1\}$ corresponding to a binary classification problem or $y_i\in\mathbb{R}$ for a regression problem is the label of the $i$-th sample, $M$ is the number of data points. The input features $\boldsymbol{X}_i$ of each sample generally consist of non-sequential features derived from the user profile, candidate item, and contextual information, together with a set of historical behavior sequences, which are defined as
\begin{equation}
\boldsymbol{X}_i = \Big[
\underset{\text{Non-Sequential Features}}{\underbrace{\boldsymbol{x}_{i\text{NS}}^{(1)},\dotsc, \boldsymbol{x}_{i\text{NS}}^{(M_\text{NS})}}},
\underset{\text{Behavior Sequences}}{\underbrace{\boldsymbol{x}_{i\text{S}}^{(1)},\dotsc, \boldsymbol{x}_{i\text{S}}^{(M_\text{S})}}}
\Big].\nonumber
\end{equation}
For CTR and CVR prediction tasks, the core objective is to establish a model to predict the click or conversion probability $\text{Pr}(y_i=1\vert\boldsymbol{X}_i)$. Before establishing the prediction model, each feature domain is mapped to an embedding vector with dimension $d_\text{domain}$ through an embedding layer $\boldsymbol{e}_i^{(j)} = \text{Embedding}(\boldsymbol{x}_i^{(j)})$. The feature embeddings of the $i$-th samples can be obtained as follows
\begin{equation}
\boldsymbol{E}_i = \Big[
\underset{\text{Non-Sequential Features}}{\underbrace{\boldsymbol{e}_{i\text{NS}}^{(1)},\dotsc, \boldsymbol{e}_{i\text{NS}}^{(M_\text{NS})}}},
\underset{\text{Behavior Sequences}}{\underbrace{\boldsymbol{e}_{i\text{S}}^{(1)},\dotsc, \boldsymbol{e}_{i\text{S}}^{(M_\text{S})}}}
\Big]=\Big[
\boldsymbol{E}_i^\text{NS},\boldsymbol{E}_i^\text{S}
\Big].\nonumber
\end{equation}

\section{Feature Tokenization}
For different types of feature embeddings, different tokenization methods are used to generate non-sequential feature tokens and sequential feature tokens, respectively. Meanwhile, the raw multi-behavior sequences are preprocessed and incorporated into the joint optimization of feature interaction and sequence modeling.

\subsection{Non-Sequential Tokenization}
The obtained non-sequential feature embeddings are manually partitioned into $NS$ semantic groups, which are expressed as
\begin{equation}
\boldsymbol{E}_i^\text{NS} = \Big[
\underset{\boldsymbol{g}_1}{\underbrace{\boldsymbol{e}_i^{(1)},\dotsc, \boldsymbol{e}_i^{(M_1)}}},
\underset{\boldsymbol{g}_2}{\underbrace{\boldsymbol{e}_i^{(M_1+1)},\dotsc, \boldsymbol{e}_i^{(M_2)}}},
\dotsc,
\underset{\boldsymbol{g}_{NS}}{\underbrace{\boldsymbol{e}_i^{(M_{NS-1}+1)},\dotsc, \boldsymbol{e}_i^{(M_{NS})}}}
\Big],\nonumber
\end{equation}
where $M_j$ denotes the total number of non-sequential features
in the first $j$ groups.
Then, the semantic group embedding $\boldsymbol{g}_j\in\mathbb{R}^{d_j}$ is projected into $T_j$ token embedding using the group-specific multi-layer perceptron (MLP) as
\begin{equation}
\boldsymbol{x}^{\text{NS}}_j=\text{Activation}(\boldsymbol{g}_jW^{(1)}_j+\boldsymbol{b}^{(1)}_j)W^{(2)}_j+\boldsymbol{b}^{(2)}_j,
\end{equation}
where $W^{(1)}_j\in\mathbb{R}^{d_j\times{d_L^{(1)}}}$, $\boldsymbol{b}^{(1)}_j\in\mathbb{R}^{d_L^{(1)}}$, $W^{(2)}_j\in\mathbb{R}^{{d_L^{(1)}}\times{T_jD}}$, $\boldsymbol{b}^{(2)}_j\in\mathbb{R}^{T_jD}$, $\boldsymbol{x}^{\mathrm{NS}}_j\in\mathbb{R}^{T_jD}$, and $\text{Activation}(\cdot)$ is the activation function. Therefore, the following non-sequential tokens can be obtained by stacking $\text{reshape}(\boldsymbol{x}^{\mathrm{NS}}_j, T_j, D)$ row-wise
\begin{equation}
\label{Eq3_1_01}
\boldsymbol{X}_{NS}=
\left[
\begin{array}{c}
\text{reshape}(\boldsymbol{x}^{\text{NS}}_1, T_1, D)\\ 
\vdots\\ 
\text{reshape}(\boldsymbol{x}^{\text{NS}}_N, T_N, D)
\end{array}
\right]
=
\left[
\begin{array}{c}
\boldsymbol{z}^{\text{NS}}_1\\ 
\vdots\\ 
\boldsymbol{z}^{\text{NS}}_{T_\text{NS}}
\end{array}
\right],
\end{equation}
where $\boldsymbol{X}_{NS}\in\mathbb{R}^{T_\text{NS}\times{D}}$ and $T_\text{NS}=\sum_{j=1}^N T_j$ is the number of non-sequential tokens.

\subsection{Sequential Tokenization}

Behavior sequence embeddings $\boldsymbol{E}_i^{\text{S}}$
consist of multi-domain behavioral sequences, which is formulated as
\[
\boldsymbol{E}_i^{\text{S}} = \Big[
\underbrace{\boldsymbol{e}_i^{(1)},\dotsc,\boldsymbol{e}_i^{(M_1)}}_{\boldsymbol{s}_1},
\underbrace{\boldsymbol{e}_i^{(M_1+1)},\dotsc,\boldsymbol{e}_i^{(M_2)}}_{\boldsymbol{s}_2},
\dotsc,
\underbrace{\boldsymbol{e}_i^{(M_{N-1}+1)},\dotsc,\boldsymbol{e}_i^{(M_N)}}_{\boldsymbol{s}_N}
\Big], 
\]
where each behavioral sequence domain $\boldsymbol{s}_j$ contains $L_j$ event embeddings of dimension $d_j$.
Here, Cross Attention is employed to compress the multi-domain behavioral sequences
\begin{equation}
\boldsymbol{O}_j
= \operatorname{CrossAttn}
  (YW_Q,\,\boldsymbol{S}_jW_K,\,\boldsymbol{S}_jW_V),
\end{equation}
where $Y\in\mathbb{R}^{L_Y\times d_Y}$ is the query input feature embeddings,
$\boldsymbol{S}_j=\operatorname{reshape}(\boldsymbol{s}_j,L_j,d_j)$
is the behavioral sequence of the $j$-th domain,
$W_Q\in\mathbb{R}^{d_Y\times d_C}$, $W_K,W_V\in\mathbb{R}^{d_j\times d_C}$, and $\boldsymbol{O}_j\in\mathbb{R}^{L_Y\times d_C}$ is the output of the cross attention. Then, a gated linear units (GLU)~\cite{dauphin2017language} is used to generate the sequential tokens, which is computed as:
\begin{equation}
\boldsymbol{x}^{\text{S}}_j
= \Big[\big(\operatorname{vec}(\boldsymbol{O}_j)U_j^{(1)}
        +\boldsymbol{c}_j^{(1)}\big)\odot \sigma\big(\operatorname{vec}(\boldsymbol{O}_j)U_j^{(2)}
        +\boldsymbol{c}_j^{(2)}\big)
\Big] U_j^{(3)}+\boldsymbol{c}_j^{(3)},
\end{equation}
where $\operatorname{vec}(\boldsymbol{O}_j)\in\mathbb{R}^{L_Y d_C}$,
$U_j^{(1)},U_j^{(2)}\in\mathbb{R}^{(L_Y d_C)\times d_U}$,
$\boldsymbol{c}_j^{(1)},\boldsymbol{c}_j^{(2)}\in\mathbb{R}^{d_U}$,
$U_j^{(3)}\in\mathbb{R}^{d_U\times (T_j D)}$,
$\boldsymbol{c}_j^{(3)}\in\mathbb{R}^{T_j D}$,
and $\sigma(\cdot)$ is the sigmoid function.
Finally, the following multi-domain sequential tokens can be obtained by stacking
$\operatorname{reshape}(\boldsymbol{x}_j^{\text{S}},T_j,D)$
row-wise:
\begin{equation}
\label{Eq_3_2_01}
\boldsymbol{X}_{S}
=
\begin{bmatrix}
\operatorname{reshape}(\boldsymbol{x}^{\text{S}}_1,T_1,D)\\
\vdots\\
\operatorname{reshape}(\boldsymbol{x}^{\text{S}}_N,T_N,D)
\end{bmatrix}
=
\begin{bmatrix}
\boldsymbol{z}^{\text{S}}_1\\
\vdots\\
\boldsymbol{z}^{\text{S}}_{T_{\text{S}}}
\end{bmatrix},
\end{equation}
where $\boldsymbol{X}_{S}\in\mathbb{R}^{T_{\text{S}}\times D}$ and
$T_{\text{S}}=\sum_{j=1}^{N}T_j$ is the total number of sequential tokens. Note that the query input feature embeddings and the corresponding sequence inputs should be determined based on the recommendation scenario.

\subsection{Raw Multi-Behavior Sequence Preprocessing}
In addition to being tokenized as model inputs, the original sequences are also incorporated as part of the model input for the co-scaling of sequential behaviors and non-sequential features. With this operation, the sequence modeling and feature interaction can be jointly optimized within a unified module. The embeddings $\boldsymbol{E}_i^\text{S}$ of the raw multi-domain behavioral sequence need to be preprocessed as follows
\begin{equation}
\label{Eq_3_3_01}
\boldsymbol{S}=
\left[
\begin{array}{c}
\text{reshape}(\boldsymbol{s}_1, L_1, d_1)W^\text{proj}_1\\ 
\vdots\\ 
\text{reshape}(\boldsymbol{s}_N, L_N, d_N)W^\text{proj}_N
\end{array}
\right]
=
\left[
\begin{array}{c}
\boldsymbol{v}_1\\ 
\vdots\\ 
\boldsymbol{v}_L
\end{array}
\right],
\end{equation}
where $W^\text{proj}_j\in\mathbb{R}^{d_j\times{D}}$, $\boldsymbol{S}\in\mathbb{R}^{L\times{D}}$, and $L=\sum_{l=1}^NL_l$.

\section{nUniMixer}
\label{nUniMixer}
In \cite{ha2026unimixerunifiedarchitecturescaling}, UniMixer makes TokenMixer learnable and optimizable via the equivalent parameterization. As given in \cite{ha2026unimixerunifiedarchitecturescaling}, the UniMixing module first performs intra-block local mixing, followed by global coordination across blocks. Actually, even the learnable UniMixer does not achieve the global element-wise mixing. We further develop a global element-wise feature mixing module, namely Dual-Axis Heterogeneous Mixer (DAHM). Besides, in UniMixer framework, the Sinkhorn-Knopp and the temperature annealing operations are used to ensure the doubly stochastic property of the mixer parameter matrices and sparsity, respectively, which leads to the complicated training strategy. To address this problem, the nUniMixer framework is designed to relax the constraints on the local and global mixing matrices. 

\subsection{Dual-Axis Heterogeneous Mixer}
\begin{figure}[ht]
\begin{center}
\centerline{\includegraphics[width=1\columnwidth]{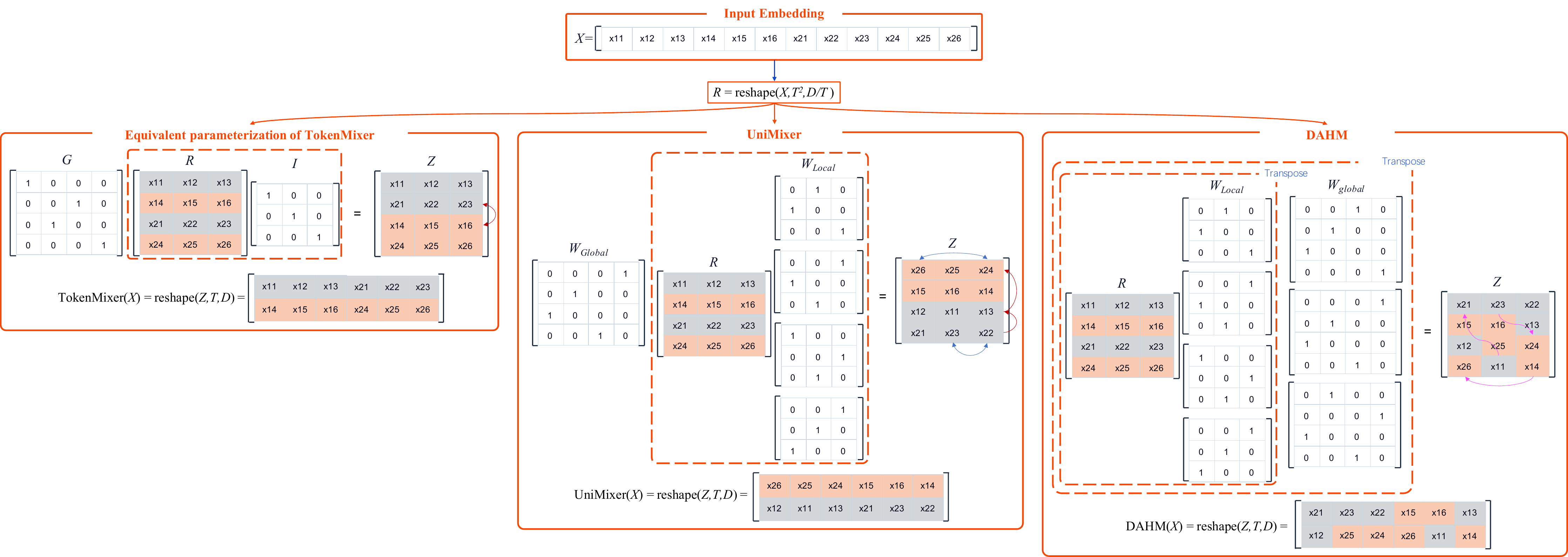}}
\caption{A numerical example of global element-wise mixing property of DAHM.}
\label{dahm_x}
\end{center}
\end{figure}

For the obtained non-sequential and sequential tokens given in (\ref{Eq3_1_01}) and (\ref{Eq_3_2_01}), similar to the UniMixer, distinct local mixing weights $W_\text{Local}^\ell$ are assigned to each token, which is expressed as
\begin{equation}
\label{Eq_4_01}
\begingroup
\renewcommand{\arraystretch}{1.55}
\setlength{\dashlinedash}{4pt}
\setlength{\dashlinegap}{3pt}
\boldsymbol{H}
=
\left[
\begin{array}{c}
\boldsymbol{z}_1W_\text{Local}^{(1)}\\ 
\vdots\\ 
\boldsymbol{z}_{T}W_\text{Local}^{(T)}
\end{array}
\right],\quad
\bar{\boldsymbol{X}}=
\left[
\begin{array}{c}
\boldsymbol{X}_{NS}\\ 
\boldsymbol{X}_{S}
\end{array}
\right]
=
\left[
\begin{array}{c}
\boldsymbol{z}_1\\ 
\vdots\\ 
\boldsymbol{z}_T
\end{array}
\right],\quad
T=T_\text{NS}+T_\text{S},
\endgroup
\end{equation}
where $W_\text{Local}^\ell\in\mathbb{R}^{D\times{D}}$. Inspired by local heterogeneous projections, we find that the global mixing operation can also achieve heterogeneous projections by transposing $W_\text{Global}H$ into $(W_\text{Global}\boldsymbol{H})^\mathsf{T}=\boldsymbol{H}^\mathsf{T}W_\text{Global}^\mathsf{T}$. Then, the DAHM block can be formulated as follows
\begin{equation}
\label{Eq_0401_02}
\begin{aligned}
\text{DAHM}(\bar{\boldsymbol{X}};W^{(\ell)}_\text{Local},W_\text{Global}^{(j)})=\left[
\begin{array}{c}
\bar{\boldsymbol{h}}_1W^{(1)}_\text{Global}\\ 
\vdots\\ 
\bar{\boldsymbol{h}}_DW^{(D)}_\text{Global}
\end{array}
\right]^{\mathsf{T}}\in\mathbb{R}^{T\times{D}},\quad
\boldsymbol{H}^\mathsf{T}
=
\left[
\begin{array}{c}
\bar{\boldsymbol{h}}_1\\ 
\vdots\\ 
\bar{\boldsymbol{h}}_{D}
\end{array}
\right]\in\mathbb{R}^{D\times{T}},
\end{aligned}
\end{equation}
where $W_\text{Global}^{(j)}\in\mathbb{R}^{T\times{T}}$.
With this operation, the DAHM module can achieve global element-wise mixing. Here, we give a concrete numerical example. According to the equivalent parameterization of TokenMixer, the UniMixer and the DAHM module designs, the numerical examples are given in Fig. \ref{dahm_x}. From the resulting matrix $Z$, it can be observed that TokenMixer enables inter-block exchange through a global mixing matrix $G$; UniMixer first performs intra-block mixer using local mixing parameter matrices, followed by block-level routing through a global mixing parameter matrix. In contrast, DAHM enables global element-level exchange without constructing the large permutation projection $W^\text{perm}$. 

To enable more effective learning of the local and global mixing matrices, inspired by \cite{ICLR2026_431d53d5}, the basis-composed
modules are introduced to dynamically generate the heterogeneous global and local mixing weight matrices $\{W_\text{Global}^{(j)}\}_{j=1}^{D}$ and $\{W^{(\ell)}_\text{Local}\}_{\ell=1}^{T}$. Define two sets of basis matrices for $W^{(\ell)}_\text{Local}$ as $\{Z^k_\text{Local}\}_{k=1}^b$, local mixing weight vectors over these bases as $\{\boldsymbol{\omega}^{(\ell)}_\text{Local}\}_{\ell=1}^{T}$, $\{Z^{(k)}_\text{Global}\}_{k=1}^b$, global mixing weight vectors over these bases as $\{\boldsymbol{\omega}^{(j)}_\text{Global}\}_{j=1}^{D}$, where $b$ is the number of the bases of local and global mixing weights and $\boldsymbol{\omega}_\text{Local}^{(i)}=[{\omega}^{(i)}_{\text{Local},1},\dotsc,{\omega}^{(i)}_{\text{Local},b}],\boldsymbol{\omega}_\text{Global}^{(i)}=[{\omega}^{(i)}_{\text{Global},1},\dotsc,{\omega}^{(i)}_{\text{Global},b}]\in\mathbb{R}^{b}$. The local and global mixing parameter matrices can be constructed as
\begin{equation}
W^{(i)}_\text{Local} = \sum_{\ell=1}^b\omega_{\text{Local},\ell}^{(i)}Z^\ell_\text{Local},\quad
W^{(i)}_\text{Global} = \sum_{\ell=1}^b\omega_{\text{Global},\ell}^{(i)}Z^\ell_\text{Global}.  
\end{equation}

\subsection{Normalized DAHM}
\begin{figure}[ht]
\begin{center}
\centerline{\includegraphics[width=1\columnwidth]{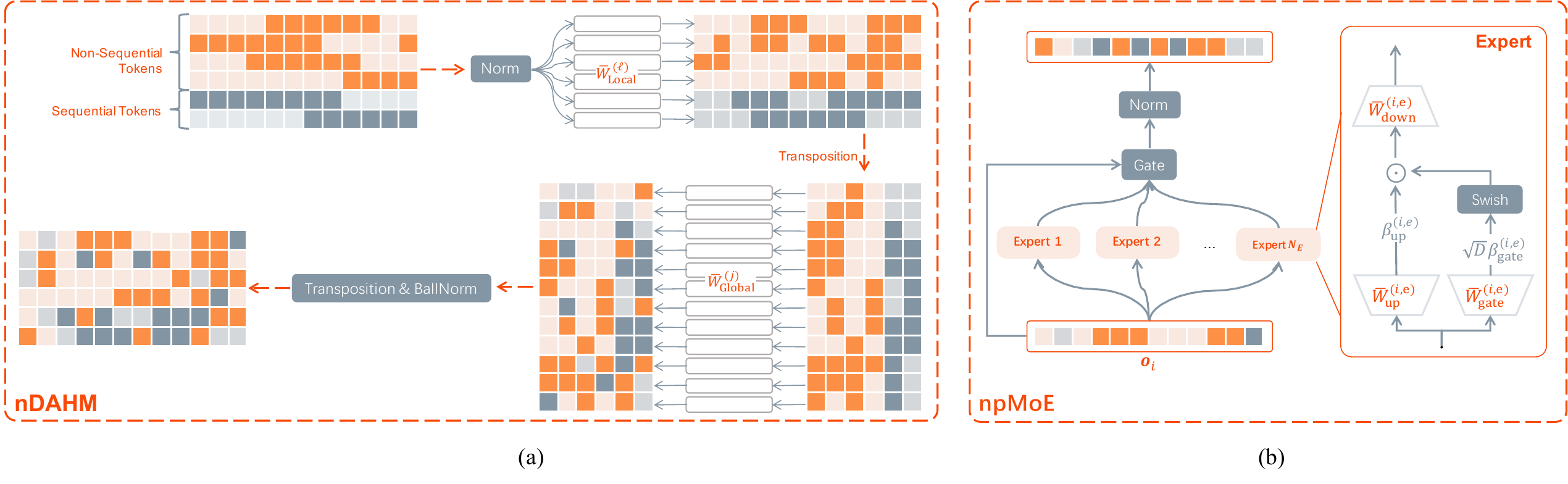}}
\caption{(a) The nDAHM module. (b) npMoE.}
\label{nDAHM_fig}
\end{center}
\end{figure}

Another challenge that needs to be addressed is eliminating the dependence of the global and local mixing matrices on sparsity and double stochasticity, thereby simplifying the complicated training process of UniMixer. Inspired by
normalized Transformer (nGPT) \cite{loshchilov2025ngpt}, this hidden state $\bar{\boldsymbol{X}}$ is normalized along its embedding dimension, i.e., 
$\tilde{\boldsymbol{X}}=\text{Norm}(\bar{\boldsymbol{X}})$, where $\text{Norm}(\cdot)$ is the $\ell_2$ norm. Differing from nGPT, we propose to normalize the global and local mixing parameter matrices $\{W_\text{Global}^{(j)}\}_{j=1}^{D}$ and $\{W^{(\ell)}_\text{Local}\}_{\ell=1}^{T}$ in DAHM, which is expressed as follows
\begin{equation}
\begin{aligned}
\bar W^{(\ell)}_\text{Local}=\text{BallNorm}(W^{(\ell)}_\text{Local}),\quad\bar W_\text{Global}^{(j)}=\text{BallNorm}(W_\text{Global}^{(j)}),\nonumber
\end{aligned}
\end{equation}
where $\text{BallNorm}(\cdot)$ is applied column-wise and differs from conventional $\ell_2$ normalization in that columns with $\ell_2$ norms no greater than 1 remain unchanged. Therefore, the normalized DAHM (nDAHM) can be obtained as 
\begin{equation}
\text{nDAHM}(\bar{\boldsymbol{X}};\bar W^{(\ell)}_\text{Local},\bar W_\text{Global}^{(j)})=\text{BallNorm}
\big(\text{DAHM}\big(\tilde{\boldsymbol{X}};\bar W^{(\ell)}_\text{Local},\bar W_\text{Global}^{(j)}\big)\big).\nonumber
\end{equation}
After nDAHM, the following learnable residual update is applied to the current model structure.
\begin{equation}
\boldsymbol{O} = \text{Norm}\big((1-\alpha_\text{M})\bar{\boldsymbol{X}}+\alpha_\text{M}\text{nDAHM}(\bar{\boldsymbol{X}};\bar W^{(\ell)}_\text{Local},\bar W_\text{Global}^{(j)})\big).\nonumber
\end{equation}
The details of the nDAHM module are shown in Fig. \ref{nDAHM_fig}(a).

\subsection{Pertoken Normalized SwiGLU and MoE} 
\paragraph{Pertoken normalized SwiGLU.} Similar to TokenMixer-Large \cite{jiang2026tokenmixer}, the pertoken SwiGLU is introduced to model the feature heterogeneity among different tokens. Differing from TokenMixer-Large, for the $i$-th row vector $\boldsymbol{o}_i$ of $O$, the per-token SwiGLU projection matrices are also normalized column-wise using BallNorm, which are expressed as
\begin{equation}
\bar W_l^{(i)}=\operatorname{BallNorm}(W_l^{(i)}),\quad l\in\{\mathrm{up},\mathrm{gate},\mathrm{down}\}.
\end{equation}
Then, the per-token normalized SwiGLU is formulated as
\begin{equation}
\text{npSwiGLU}(\boldsymbol{o}_i)=\text{Norm}\bigg(
\Big[
  \big((\boldsymbol{o}_i\bar{W}_{\text{up}}^{(i)})\odot\boldsymbol{\beta}_{\text{up}}\big)
  \odot\text{Swish}\big(
    \sqrt{D}\,(\boldsymbol{o}_i\bar{W}_{\text{gate}}^{(i)})\odot\boldsymbol{\beta}_{\text{gate}}
  \big)
\Big]\bar{W}_{\text{down}}^{(i)}
\bigg),
\end{equation}
where $\boldsymbol{\beta}_{\mathrm{up}},
\boldsymbol{\beta}_{\mathrm{gate}}
\in\mathbb{R}_{\geq0}^{nD}$ are learnable dimension-wise
scaling vectors shared across tokens, $\bar W_{\mathrm{up}}^{(i)},\bar W_{\mathrm{gate}}^{(i)}\in\mathbb{R}^{D\times nD}$, $\bar W_{\mathrm{down}}^{(i)}\in\mathbb{R}^{nD\times D}$, and $n$ controls the hidden dimension. The outputs are stacked and normalized row-wise, followed by a learnable residual update
\begin{equation}
\boldsymbol{Y}=\operatorname{Norm}\big((1-\alpha_\text{F})\boldsymbol{O}+\alpha_\text{F}\text{npSwiGLU}(\boldsymbol{O})\big).\nonumber
\end{equation}
Here, $\alpha_\text{M},\alpha_\text{F}\in(0.05,1)$ are independently learnable, and $Y$ is the complete nUniMixer block output. After the last block, mean pooling and $\ell_2$ normalization are applied before the task-specific towers. 

\paragraph{Pertoken Normalized MoE.} Then, the corresponding pertoken Normalized MoE (npMoE) can also be designed. For each token $\boldsymbol{o}_i$ in the output of nDAHM, $N_E$ experts with a nSwiGLU structure and an input-dependent gating mechanism are used to process it, which can be written as 
\begin{equation}
\begin{aligned}
\text{npMoE}(\boldsymbol{o}_i)=&\;\text{Norm}\Big(\sum_{e=1}^{N_E}g_{i,e}(\boldsymbol{o}_i)\bigg[
(\beta^{(i,e)}_\text{up}\boldsymbol{o}_i\bar{W}_\text{up}^{(i,e)})
\odot\text{Swish}\bigg(
\sqrt{D}\beta^{(i,e)}_\text{gate}\boldsymbol{o}_i\bar{W}_\text{gate}^{(i,e)}\bigg)\bar{W}_\text{down}^{(i,e)}\bigg]\Big),\\
g_{i}(\boldsymbol{o}_i)=&\;\text{softmax}(\text{MLP}(\boldsymbol{o}_i))=\left[g_{i,1}, g_{i,2}, \dotsc, g_{i,N_E}\right].
\end{aligned}
\end{equation}
Then, the learnable residual update of the npMoE module is given as follows
\begin{equation}
\boldsymbol{Y}=\operatorname{Norm}\big((1-\alpha_\text{F})\boldsymbol{O}+\alpha_\text{F}\text{npMoE}(\boldsymbol{O})\big).\nonumber
\end{equation}
The details of the npMoE module are shown in Fig. \ref{nDAHM_fig}(b).
\subsection{nUniMixer vs. nTransformer}
\begin{figure}[ht]
\begin{center}
\centerline{\includegraphics[width=1\columnwidth]{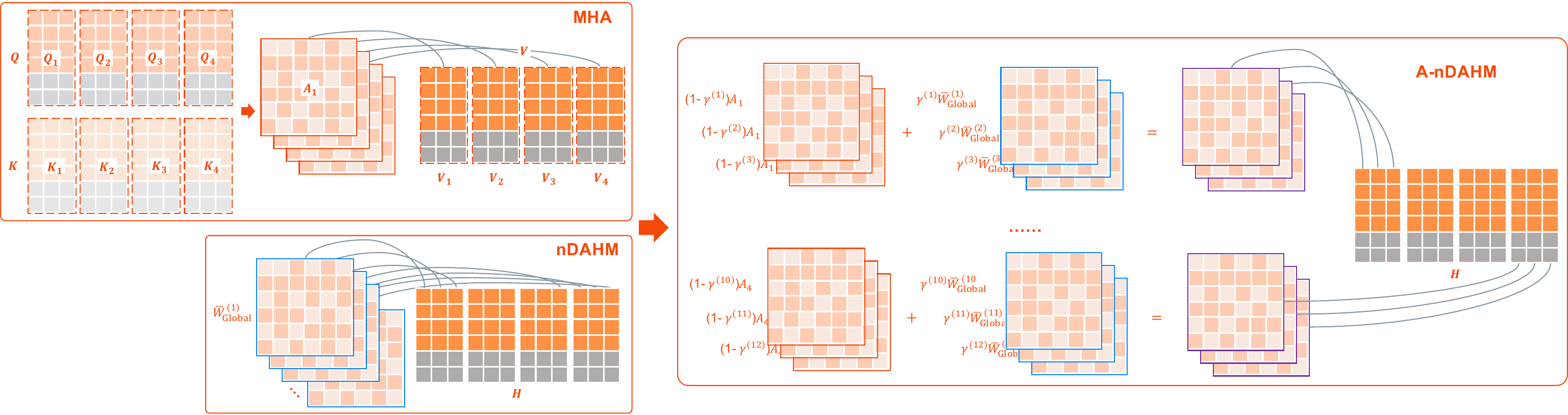}}
\caption{Illustrations of MHA and DAHM.}
\label{MHA_DAHM}
\end{center}
\end{figure}

\begin{table}[ht]
\caption{nUniMixer vs. nTransformer.}
\label{Tab_0301}
\centering
\begin{tabular}{ccc}
\toprule
Transformer &nTransformer &nUniMixer\\
\midrule
$\boldsymbol{X}_\text{A}\leftarrow\text{Attention}(\text{RMSNorm}(\bar{\boldsymbol{X}}))$ 
&$\boldsymbol{X}_\text{A}\leftarrow\text{Norm}(\text{Attention}(\bar{\boldsymbol{X}}))$ 
&$\boldsymbol{X}_\text{M}\leftarrow\text{BallNorm}
\big(\text{DAHM}(\text{Norm}(\bar{\boldsymbol{X}})))$ \\
$\boldsymbol{O}\leftarrow\bar{\boldsymbol{X}}+\boldsymbol{X}_\text{A}$
&$\boldsymbol{O}\leftarrow\text{Norm}(\bar{\boldsymbol{X}}+\alpha_\text{A}(\boldsymbol{X}_\text{A}-\bar{\boldsymbol{X}}))$
&$\boldsymbol{O}\leftarrow\text{Norm}(\bar{\boldsymbol{X}}+\alpha_\text{M}(\boldsymbol{X}_\text{M}-\bar{\boldsymbol{X}}))$ \\
$\boldsymbol{O}_\text{F}\leftarrow\text{MLP}(\text{RMSNorm}(\boldsymbol{O}))$
&$\boldsymbol{O}_\text{F}\leftarrow\text{Norm}(\text{MLP}(\boldsymbol{O}))$
&$\boldsymbol{O}_\text{F}\leftarrow\text{BallNorm}(\text{pSwiGLU}(\boldsymbol{O}))$ \\
$\boldsymbol{Y}\leftarrow\text{RMSNorm}(\boldsymbol{O}+\boldsymbol{O}_\text{F})$
&$\boldsymbol{Y}\leftarrow\text{Norm}(\boldsymbol{O}+\alpha_\text{F}(\boldsymbol{O}_\text{F}-\boldsymbol{O}))$
&$\boldsymbol{Y}\leftarrow\text{Norm}(\boldsymbol{O}+\alpha_\text{F}(\boldsymbol{O}_\text{F}-\boldsymbol{O}))$ \\
\bottomrule
\end{tabular}
\end{table}
Table~\ref{Tab_0301} summarizes the differences among Transformer,
nTransformer, and nUniMixer. Unlike Transformer and nTransformer, nUniMixer employs the nDAHM architecture to achieve element-wise global feature interactions and uses npSwiGLU/nMoE to implement per-token feed-forward connections. While the multi-head attention (MHA) mechanism in Transformers allows the model to jointly attend to information from different representation subspaces at different positions \cite{NIPS2017_3f5ee243}. 
For natural language processing (NLP) tasks, each token corresponds to a word embedding with a distinct and concrete semantic meaning. MHA is therefore an efficient and appropriate mechanism for extracting and aggregating information from different representation subspaces at different positions. In recommendation scenarios, however, a single token composed of heterogeneous features within a semantic group typically represents the contextual information of a set of features with identical or similar semantics. Simply applying MHA may be insufficient for feature interaction. Here, we find a connection between MHA and DAHM. Considering the standard MHA mechanism with heterogeneous feature interactions, under the given hidden state $\bar{\boldsymbol{X}}\in\mathbb{R}^{T\times{D}}$ as (\ref{Eq_4_01}), we first compute the $\boldsymbol{Q}$, $\boldsymbol{K}$, and $\boldsymbol{V}$ through three types of matrices $W^{(j)}_Q, W^{(j)}_K, W^{(j)}_V\in\mathbb{R}^{D\times{d}_\text{a}}$, respectively,
\begin{equation}
\boldsymbol{Q}=\left[
\begin{array}{c}
\boldsymbol{z}_1W_Q^{(1)}\\ 
\vdots\\ 
\boldsymbol{z}_{T}W_Q^{(T)}
\end{array}
\right]\in\mathbb{R}^{T\times{d_\text{a}}}\quad
\boldsymbol{K}=\left[
\begin{array}{c}
\boldsymbol{z}_1W_K^{(1)}\\ 
\vdots\\ 
\boldsymbol{z}_{T}W_K^{(T)}
\end{array}
\right]\in\mathbb{R}^{T\times{d_\text{a}}},\quad
\boldsymbol{V}=\left[
\begin{array}{c}
\boldsymbol{z}_1W_V^{(1)}\\ 
\vdots\\ 
\boldsymbol{z}_{T}W_V^{(T)}
\end{array}
\right]\in\mathbb{R}^{T\times{d_\text{a}}}.
\end{equation}
Then $\boldsymbol{Q}$, $\boldsymbol{K}$, and $\boldsymbol{V}$ are sliced into $N_\text{h}$ heads for the following MHA computation:
\begin{equation}
\label{Eq0404_01}
\begin{aligned}
\boldsymbol{Q}=&\left[
\begin{array}{ccc}
\boldsymbol{Q}_1,\dotsc,\boldsymbol{Q}_{N_\text{h}}
\end{array}
\right],\quad
\boldsymbol{K}=\left[
\begin{array}{ccc}
\boldsymbol{K}_1,\dotsc,\boldsymbol{K}_{N_\text{h}}
\end{array}
\right],\quad
\boldsymbol{V}=\left[
\begin{array}{ccc}
\boldsymbol{V}_1,\dotsc,\boldsymbol{V}_{N_\text{h}}
\end{array}
\right],\\
\bar{\boldsymbol{O}}=&\left[
\begin{array}{ccc}
\bar{\boldsymbol{O}}_1,\dotsc,\bar{\boldsymbol{O}}_{N_\text{h}}
\end{array}
\right],\quad
\bar{\boldsymbol{O}}_h=\boldsymbol{A}_h\boldsymbol{V}_h=\text{softmax}\bigg(\frac{\boldsymbol{Q}_h\boldsymbol{K}^\mathsf{T}_h}{\sqrt{d_\text{a}/N_\text{h}}}\bigg)\boldsymbol{V}_h.
\end{aligned}
\end{equation}
The illustrations of MHA and nDAHM are given in Fig. \ref{MHA_DAHM}.
For each head, a shared attention weight matrix $A_h$ is computed to weight the value matrix of the current head. On the other hand, the nDAHM module applies normalized global mixing matrices to weight the values in each column. This is equivalent to setting the number of attention heads equal to the embedding dimension while disregarding how the attention scores are generated. That is, each column corresponds to an individual head. In attention-based recommender models, for the fixed embedding dimension $d_\text{a}$, as the number of attention heads increases, the embedding dimension used to compute attention scores decreases accordingly. Consequently, the input-dependent attention scores become progressively less capable of capturing the attention-weight relationships between pairs of tokens. From the perspective of feature mixing, partitioning features into a larger number of heads weakens the global element-wise mixing. Therefore, we can use the global element-wise mixing of nDAHM and the sample-wise attention weights of MHA by introducing a set of global mixing matrices to the attention weight of  each head.
Combining (\ref{Eq_0401_02}) and (\ref{Eq0404_01}), the multi-head attention-based DAHM (A-DAHM) can be obtained as follows
\begin{equation}
\label{Eq_0404_02}
\begin{aligned}
\text{A-DAHM}(\bar{\boldsymbol{X}};W^{(\ell)}_\text{Local},W_\text{Global}^{(j)})=\left[
\begin{array}{c}
\bar{\boldsymbol{h}}_1[\gamma^{(1)}W^{(1)}_\text{Global}+(1-\gamma^{(1)})A^\mathsf{T}_1]\\ 
\vdots\\ 
\bar{\boldsymbol{h}}_D[\gamma^{(D)}W^{(D)}_\text{Global}+(1-\gamma^{(D)})A^\mathsf{T}_{N_h}]
\end{array}
\right]^{\mathsf{T}}\in\mathbb{R}^{T\times{D}},
\end{aligned}
\end{equation}
where $\gamma^{(j)}$ is a head-wise learnable parameter. Then, the A-nDAHM can also be obtained by
\begin{equation}
\text{A-nDAHM}(\bar{\boldsymbol{X}};\bar W^{(\ell)}_\text{Local},\bar W_\text{Global}^{(j)})=\text{BallNorm}
\big(\text{A-DAHM}\big(\tilde{\boldsymbol{X}};\bar W^{(\ell)}_\text{Local},\bar W_\text{Global}^{(j)}\big)\big).
\end{equation}
To verify the performance and efficiency of nTransformer, nUniMixer, and A-nDAHM in the recommendation system, we conduct the extensive experiments on 17 prediction tasks across four public datasets in Appendix~\ref{sec:ntransformer-comparison}. 

\section{nUniMixer-Seq}
In a general scaling module, the multi-domain behavioral sequences are first compressed into a set of sequential tokens and then fed into the model together with non-sequential tokens. These designs prevent sequence modeling and feature interaction from being jointly optimized: the feature-interaction module cannot perceive the sequence-modeling process, while the preceding sequence-modeling module may not align well with subsequent feature interactions. Consequently, an extracted sequence representation that is misaligned with downstream feature interactions may be improperly utilized by the feature-interaction module, preventing the sequential information from being fully exploited. Therefore, in this section, we inject the original sequence into each layer and jointly optimize sequence modeling and feature interaction within a unified module, termed nUniMixer-Seq.
\begin{figure}[ht]
\begin{center}
\centerline{\includegraphics[width=1\columnwidth]{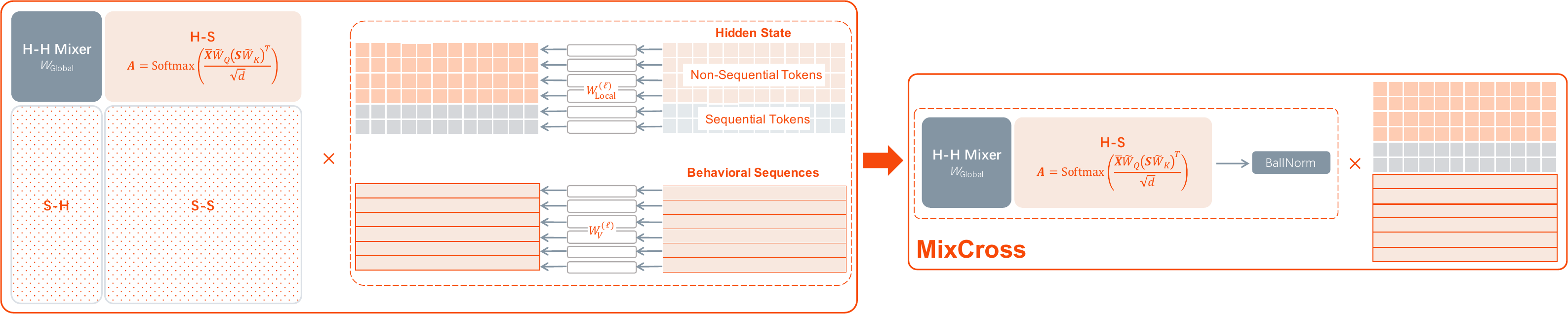}}
\caption{The derivation of the MixCross module.}
\label{full_unimixer_seq}
\end{center}
\end{figure}

\paragraph{Co-Scaling of Sequential Behaviors and Non-Sequential Features.}
In recommender systems, cross attention is commonly used for sequence modeling to extract and compress the most relevant behavioral information. Given different behavioral sequences and users, the relevant behaviors may come from entirely different domains and positions. In contrast, the mixing module can only mix information at fixed positions of elements. Its mixing pattern remains unchanged across different inputs and therefore cannot adapt to the input. Therefore, the DAHM is insufficient for sequence modeling. Leveraging the advantages of UniMixer’s \cite{ha2026unimixerunifiedarchitecturescaling} unified theoretical framework, we perform feature interaction and sequence modeling within a single module. A straightforward approach to incorporating raw multi-behavior sequence to the model is shown in the left subfigure in Fig. \ref{full_unimixer_seq}, where the interaction between the raw sequence and the hidden state is modeled using cross-attention scores, while interactions among hidden states are modeled using the global mixing matrix in nDAHM. Considering that the hidden states contain sequential tokens and that the raw sequence length introduces substantial computational overhead, we remove the S–H and S–S interactions and the corresponding computation process is shown in the right subfigure in Fig. \ref{full_unimixer_seq}. With this operation, we achieve the goal of integrating information from the original sequences into the hidden states. Specifically, we use $W_\text{Global}$ in DAHM as the mixing weights among tokens in the hidden state and cross attention weights to aggregate information from the raw sequence into the hidden states. We refer to this module, which jointly optimizes feature interaction and sequence modeling, as MixCross. It can be formulated as follows:
\begin{equation}
\label{Eq_5_01}
\begingroup
\renewcommand{\arraystretch}{1.55}
\setlength{\dashlinedash}{4pt}
\setlength{\dashlinegap}{3pt}
\begin{aligned}
\text{MixCross}(\boldsymbol{H},\boldsymbol{S})
=&\;
\text{BallNorm}\Bigg(\left[
\begin{array}{c:c}
W_\text{Global}
& \text{softmax}\bigg(\frac{\bar{\boldsymbol{X}}\tilde{W}_Q(\boldsymbol{S}\tilde{W}_K)^{\mathsf{T}}}{\sqrt{d}}\bigg)
\end{array}
\right]\Bigg)
\left[
\begin{array}{c}
\boldsymbol{H}\\ 
\boldsymbol{S}\tilde{W}_V,
\end{array}
\right]
\end{aligned}
\endgroup
\end{equation}
where $\text{BallNorm}(\cdot)$ is applied row-wise and the corresponding cross attention is heterogeneous and is expressed as
\begin{equation}
\label{Eq3_01}
\bar{\boldsymbol{X}}\tilde{W}_Q=\left[
\begin{array}{c}
\bar{\boldsymbol{x}}_1W^{(1)}_Q\\ 
\vdots\\ 
\bar{\boldsymbol{x}}_TW^{(T)}_Q \\ 
\end{array}
\right]\in\mathbb{R}^{T\times{d}},
\boldsymbol{S}\tilde{W}_K=\left[
\begin{array}{c}
\boldsymbol{s}_1W^{(1)}_K\\ 
\vdots\\ 
\boldsymbol{s}_LW^{(L)}_K \\ 
\end{array}
\right]\in\mathbb{R}^{L\times{d}},
\boldsymbol{S}\tilde{W}_V=\left[
\begin{array}{c}
\boldsymbol{s}_1W^{(1)}_V\\ 
\vdots\\ 
\boldsymbol{s}_LW^{(L)}_V \\ 
\end{array}
\right]\in\mathbb{R}^{L\times{D}}.\nonumber
\end{equation}

\paragraph{The Equivalent Formulation of MixCross}
Note that in \eqref{Eq_5_01}, as the number of tokens $T$ and the length $L$ of the behavioral sequence increase, computing token interactions and sequence modeling in a single operation through a highly rectangular matrix multiplication imposes a substantial demand on GPU memory, which can easily lead to out-of-memory (OOM) errors. Therefore, we apply an equivalent mathematical transformation to avoid intermediate variables of sizes $[T, T+L]$ and $[T+L, D]$ during computation. The MixCross module (\ref{Eq_5_01}) can be rewritten as
\begin{equation}
\label{Eq_5_02}
\text{MixCross}(\boldsymbol{H},\boldsymbol{S})
=
\frac{W_\text{Global}\boldsymbol{H}+\boldsymbol{A}\boldsymbol{S}\tilde{W}_V}{\max\!\left(1,\sqrt{\text{Norm}^2(W_\text{Global})+\text{Norm}^2(\boldsymbol{A})}\right)},
\end{equation}
where $\text{Norm}$ is $\ell_2$ normalization and applied row-wise, and $\boldsymbol{A}=\text{softmax}\bigg(\frac{\bar{\boldsymbol{X}}\tilde{W}_Q(\boldsymbol{S}\tilde{W}_K)^\mathsf{T}}{\sqrt{d}}\bigg)$. Therefore, the equivalent transformation is illustrated in Fig. \ref{nunimixer_seq}. The detailed proof is provided in Appendix \ref{EquivalentFormulationnUniMixerSeq}. 
\begin{figure}[ht]
\begin{center}
\centerline{\includegraphics[width=1\columnwidth]{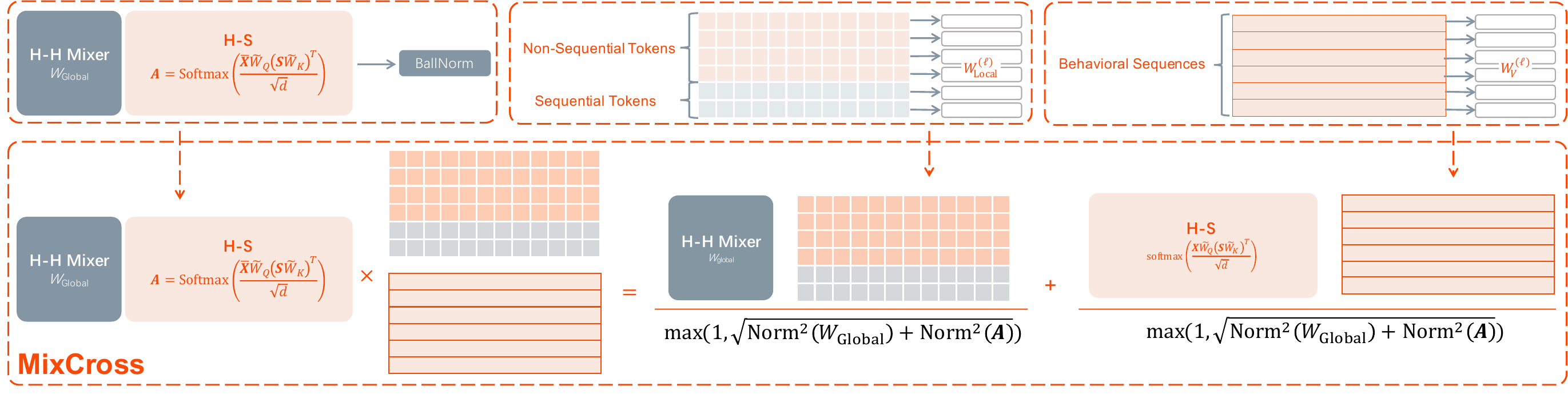}}
\caption{The Equivalent transformation of the MixCross module.}
\label{nunimixer_seq}
\end{center}
\end{figure}

Considering the nDAHM structure, the term $W_\text{Global}\boldsymbol{H}$ in MixCross can be replaced by nDAHM structure. Therefore, the MixCross design (\ref{Eq_5_02}) can be further optimized as follows:
\begin{equation}
\text{nMixCross}(\bar{\boldsymbol{X}},\boldsymbol{S})
=\frac{\text{nDAHM}(\bar{\boldsymbol{X}};W^{(\ell)}_\text{Local},W_\text{Global}^{(j)})+\boldsymbol{A}\tilde{\boldsymbol{S}}\text{BallNorm}(\tilde{W}_V)}{\max\!\left(1,\sqrt{\text{Norm}^2(W^{(j)}_\text{Global})+\text{Norm}^2(\boldsymbol{A})}\right)},\nonumber
\end{equation}
where $\tilde{\boldsymbol{S}}=\text{Norm}(\boldsymbol{S})$. Then, the following learnable residual update is used to the nMixCross module
\begin{equation}
\boldsymbol{O} = \text{Norm}\big((1-\alpha_\text{M})\bar{\boldsymbol{X}}+\alpha_\text{M}\text{BallNorm}(\text{nMixCross}(\bar{\boldsymbol{X}},\boldsymbol{S}))\big).\nonumber
\end{equation}
With this operation, we integrate feature interaction and sequence modeling within a unified module. At each layer, the hidden state $\bar{\boldsymbol{X}}$ consistently retrieves the most relevant information from the original behavioral sequence. The nUniMixer-Seq framework is given in Fig. \ref{nunimixer_seq_framework}. This process aligns sequence extraction and compression with the feature interactions at the current layer, enabling their joint optimization. Furthermore, the normalization operation prevents information from the original sequence from overwhelming the hidden state. 

To examine whether feature mixing should precede sequence retrieval,
we compare the parallel nUniMixer-Seq architecture with a serial variant
similar to the serial design of MixFormer~\cite{huang2026mixformer}
on the same four public datasets. Table~\ref{tab:seq-serial-comparison} in
Appendix~\ref{app:seq-serial-comparison} reports the results for each task.

\section{User-Item Decoupled nUniMixer-Seq}
\begin{figure}[ht]
\begin{center}
\centerline{\includegraphics[width=1\columnwidth]{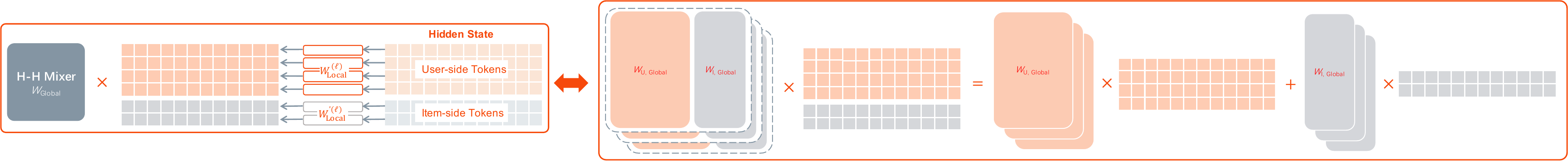}}
\caption{The illustration of the user-item decoupled DAHM.}
\label{UI_DAHM}
\end{center}
\end{figure}

\begin{figure}[ht]
\begin{center}
\centerline{\includegraphics[width=0.7\columnwidth]{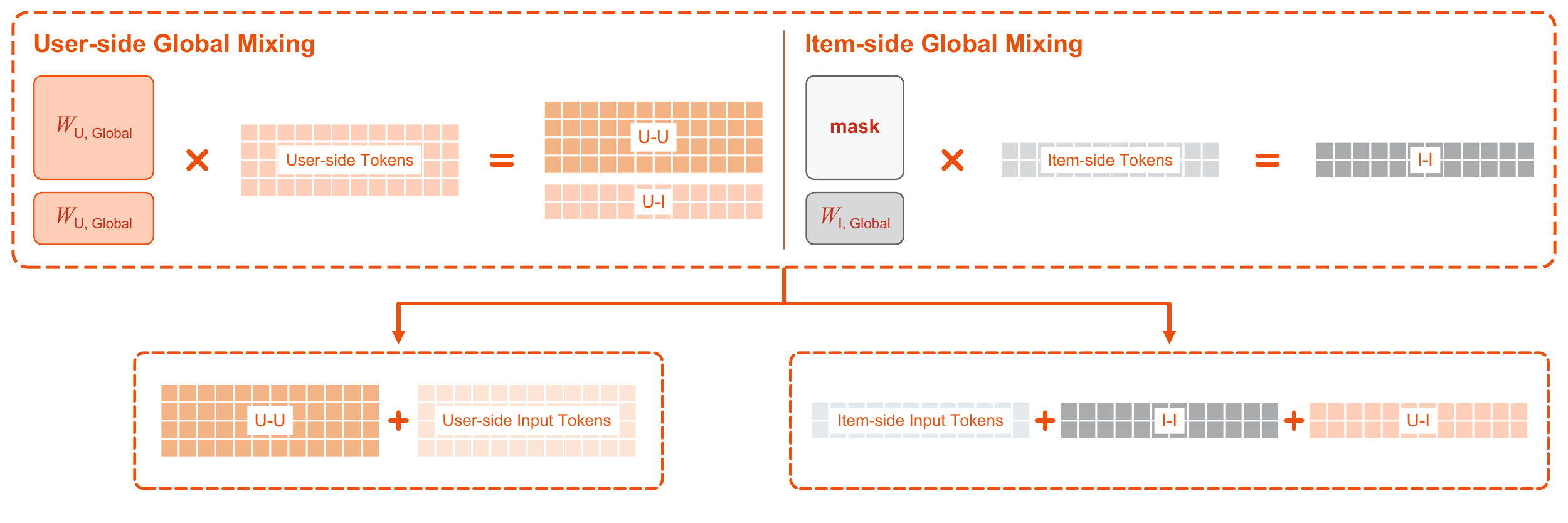}}
\caption{The user-side and item-side global mixing processes.}
\label{GlobalMixing-OriginalStyle}
\end{center}
\end{figure}

In this section, we give a User-Item decoupled nUniMixer-Seq variant to share the user-side computation across multiple targets within a single request. Consequently, the computational overhead is substantially reduced.
\paragraph{User-Item Decoupled DAHM.} Considering the hidden state $\bar{\boldsymbol{X}}$ given in (\ref{Eq_4_01}), we divide the tokens in $\bar{\boldsymbol{X}}$ into user-side tokens and item-side tokens. Then, the local mixing result can be expressed as follows
\begin{equation}
\label{Eq_6_01}
\begingroup
\renewcommand{\arraystretch}{1.55}
\setlength{\dashlinedash}{4pt}
\setlength{\dashlinegap}{3pt}
\boldsymbol{H}=
\left[
\begin{array}{c}
\bar{\boldsymbol{Z}}^{\text{U}}\\ 
\bar{\boldsymbol{Z}}^{\text{I}}
\end{array}
\right]
=
\left[
\begin{array}{c}
\boldsymbol{z}^{\text{U}}_1W_\text{Local}^{(1)}\\ 
\vdots\\ 
\boldsymbol{z}^{\text{U}}_{T_\text{U}}W_\text{Local}^{(T_\text{U})}\\
\hdashline
\boldsymbol{z}^{\text{I}}_1W_\text{Local}^{'(1)}\\ 
\vdots\\ 
\boldsymbol{z}^{\text{I}}_{T_\text{I}}W_\text{Local}^{'(T_\text{I})}
\end{array}
\right],\quad\\
\boldsymbol{H}^{\mathsf{T}}=\left[
\begin{array}{c}
\bar{\boldsymbol{Z}}^{\text{U}}\\ 
\bar{\boldsymbol{Z}}^{\text{I}}
\end{array}
\right]^\mathsf{T}
=\left[
\begin{array}{cc}
\bar{\boldsymbol{Z}}^{\text{U}\mathsf{T}}&
\bar{\boldsymbol{Z}}^{\text{I}\mathsf{T}}
\end{array}
\right],
\endgroup
\end{equation}
where $\boldsymbol{z}^{\text{U}}_j$ and $\boldsymbol{z}^{\text{I}}_j$ are user-side tokens and item-side tokens, respectively. According to (\ref{Eq_6_01}) and the DAHM module, we can obtain the following decoupled formulation of user and item tokens by decomposing the global mixing matrices
\begin{equation}
\label{Eq_6_02}
\begin{aligned}
\text{DAHM}(\bar{\boldsymbol{X}};W^{(\ell)}_\text{Local},W_\text{Global}^{(j)})
=\underset{\text{User-side}}{\underbrace{\left[
\begin{array}{c}
\boldsymbol{\alpha}_1^\text{U}W^{(1)}_\text{U,Global}\\ 
\vdots\\ 
\boldsymbol{\alpha}_D^\text{U}W^{(D)}_\text{U,Global}
\end{array}
\right]}}^{\mathsf{T}}+
\underset{\text{Item-side}}{\underbrace{\left[
\begin{array}{c}
\boldsymbol{\alpha}_1^\text{I}W^{(1)}_\text{I,Global}\\ 
\vdots\\ 
\boldsymbol{\alpha}_D^\text{I}W^{(D)}_\text{I,Global}
\end{array}
\right]}}^{\mathsf{T}},
\end{aligned}
\end{equation}
where the definitions of $\boldsymbol{\alpha}_j^\text{U}$, $\boldsymbol{\alpha}_j^\text{I}$, $W^{(j)}_\text{U,Global}$, and $W^{(j)}_\text{I,Global}$ are given as follows
\begin{equation}
\bar{\boldsymbol{Z}}^{\text{U}\mathsf{T}}=\left[
\begin{array}{c}
\boldsymbol{\alpha}_1^{\text{U}}\\
\vdots\\
\boldsymbol{\alpha}_D^{\text{U}}
\end{array}
\right]
,\quad
\bar{\boldsymbol{Z}}^{\text{I}\mathsf{T}}=\left[
\begin{array}{c}
\boldsymbol{\alpha}_1^{\text{I}}\\
\vdots\\
\boldsymbol{\alpha}_D^{\text{I}}
\end{array}
\right],\quad
W_\text{Global}^{(j)}
=\left[
\begin{array}{c}
W_\text{U,Global}^{(j)}\\
W_\text{I,Global}^{(j)}
\end{array}
\right]\nonumber
\end{equation}
Therefore, the DAHM can be equivalently decoupled into user-side and item-side computations, which is shown in Fig. \ref{UI_DAHM}. 
Since the user-side computation is shared across multiple targets within a single request, the user-side tokens interact only with other user-side tokens, while item-side tokens interact with both user-side and item-side tokens. An example of the user-side and item-side global mixing processes is given in Fig. \ref{GlobalMixing-OriginalStyle}. 

\begin{figure}[ht]
\begin{center}
\centerline{\includegraphics[width=0.7\columnwidth]{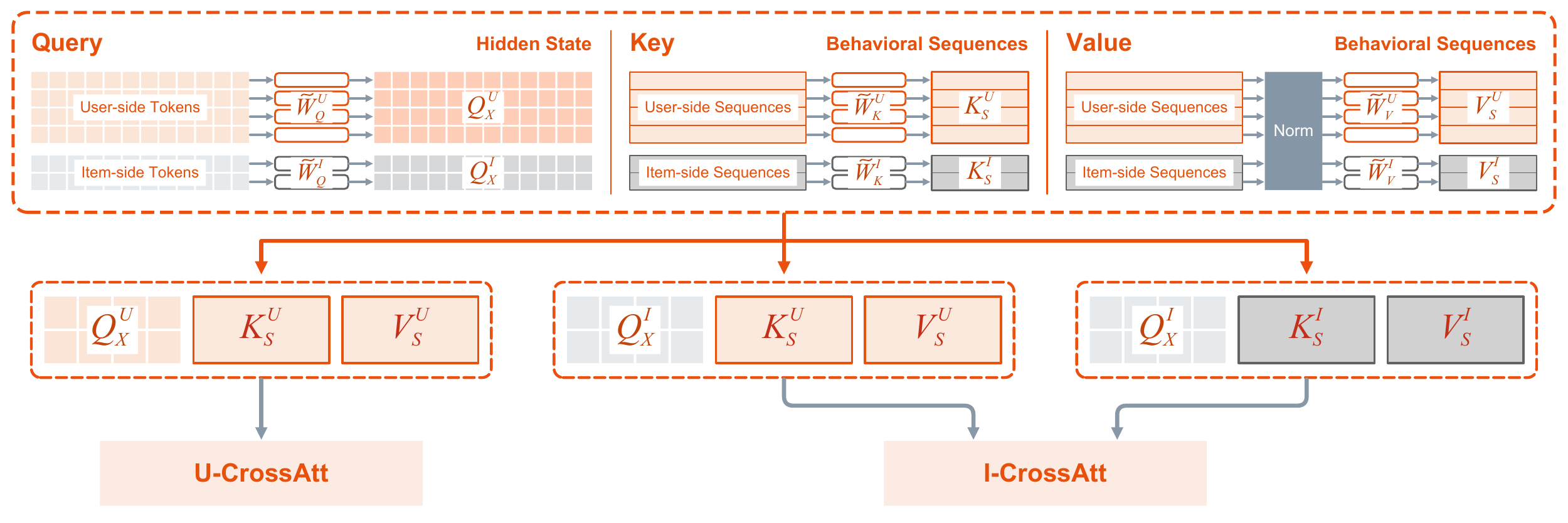}}
\caption{The illustration of U-CrossAtt and I-CrossAtt.}
\label{UI_CrossAtt}
\end{center}
\end{figure}

\paragraph{User-Item Decoupled Cross Attention.}
For the nMixCross module, in addition to decoupling nDAHM, we also need to obtain a User-Item decoupled approximation to its internal cross-attention. Note that the raw multi-behavior sequences also include user-side and item-side sequences. Considering (\ref{Eq_3_3_01}), we divide the sequences in $\boldsymbol{S}$ into user-side sequences and item-side sequences, which is rewritten as 
\begin{equation}
\text{softmax}\bigg(\frac{\tilde{\boldsymbol{X}}\tilde{W}_Q(\tilde{\boldsymbol{S}}\tilde{W}_K)^\mathsf{T}}{\sqrt{d}}\bigg)\tilde{\boldsymbol{S}}\text{BallNorm}(\tilde{W}_V)
=
\text{softmax}(\left[
\begin{array}{cc}
Q^{\text{U}}_XK_S^{\text{U}\mathsf{T}} & Q^{\text{U}}_XK_S^{\text{I}\mathsf{T}}\\
Q^{\text{I}}_XK_S^{\text{U}\mathsf{T}} & Q^{\text{I}}_XK_S^{\text{I}\mathsf{T}}
\end{array}
\right]/\sqrt{d})
\left[
\begin{array}{c}
V_S^{\text{U}}\\
V_S^{\text{I}}
\end{array}
\right],\nonumber
\end{equation}
where $Q_X$, $K_S$, and $V_S$ are defined as follows
\begin{equation}
\begingroup
\renewcommand{\arraystretch}{1.55}
\setlength{\dashlinedash}{4pt}
\setlength{\dashlinegap}{4pt}
\left[
\begin{array}{c}
Q_X^\text{U}\\
\hdashline
Q_X^\text{I}
\end{array}
\right]
=
\left[
\begin{array}{c}
\tilde{X}^\text{U}\tilde{W}_Q^\text{U}\\
\hdashline
\tilde{X}^\text{I}\tilde{W}_Q^\text{I}
\end{array}
\right]
=\tilde{\boldsymbol{X}}\tilde{W}_Q,\quad
\left[
\begin{array}{c}
K_S^\text{U}\\
\hdashline
K_S^\text{I}
\end{array}
\right]
=
\left[
\begin{array}{c}
S^\text{U}\tilde{W}_K^\text{U}\\
\hdashline
S^\text{I}\tilde{W}_K^\text{I}
\end{array}
\right]
=
\boldsymbol{S}\tilde{W}_K
,\quad
\left[
\begin{array}{c}
V_S^\text{U}\\
\hdashline
V_S^\text{I}
\end{array}
\right]
=\tilde{\boldsymbol{S}}\text{BallNorm}(\tilde{W}_V).
\nonumber
\endgroup
\end{equation}
Therefore, the User-Item decoupled cross attention is designed to share the user-side computation as shown in Fig. \ref{UI_CrossAtt}, which is computed as 
\begin{equation}
\label{Eq_6_2_01}
\text{U-CrossAtt}(\tilde{\boldsymbol{X}},\tilde{\boldsymbol{S}})
=\text{softmax}\Big(\frac{Q^{\text{U}}_XK_S^{\text{U}^\mathsf{T}}}{\sqrt{d}}\Big)V_S^{\text{U}},\;
\text{I-CrossAtt}(\tilde{\boldsymbol{X}},\tilde{\boldsymbol{S}})=\text{softmax}\Big(\frac{[Q^{\text{I}}_XK_S^{\text{U}^\mathsf{T}},Q^{\text{I}}_XK_S^{\text{I}^\mathsf{T}}]}{\sqrt{d}}	\Big)\begin{bmatrix}V_S^{\text{U}}\\V_S^{\text{I}}\end{bmatrix}.
\end{equation}

\paragraph{The User-Item Decoupled nUniMixer-Seq Framework.}
According to the user-item decoupled DAHM (\ref{Eq_6_02}) and cross attention (\ref{Eq_6_2_01}), the User-Item decoupled nUniMixer-Seq framework, termed as UI-nUniMixer-Seq, is shown in Fig. \ref{nunimixer_seq_framework}(b). The user-side tokens (U-Tokens) and behavior sequences (U-Sequences) are used to compute the user-side signal, which are shared across multiple targets within a single request. On the other hand, I-Tokens, U-Tokens, U-Sequences, and I-Sequences are used to compute the item-side signal, which is decoupled from the user-side computation. The learnable residual update and npSwiGLU/npMoE are also applied to the user-side and the item-side computation.

\section{Experiments}
\label{Experiments}
In this section, we conduct extensive experiments to compare the performance and efficiency of the present \textbf{nUniMixer}, \textbf{nUniMixer-Seq}, and \textbf{UI-nUniMixer-Seq} architectures with existing state-of-the-art (SOTA) approaches and to answer the
following questions:
\begin{itemize}
    \item \textbf{RQ1: Performance and Efficiency Comparison.} Do the overall performance and efficiency of the nUniMixer, nUniMixer-Seq, and UI-nUniMixer-Seq architectures outperform the SOTA architecture on both public and industrial datasets?

    \item \textbf{RQ2: Scaling Laws for Ranking Models.} Do the present nUniMixer and nUniMixer-Seq architectures exhibit scaling laws?
    
    \item \textbf{RQ3: Ablation Studies.} How do individual components contribute to performance of nUniMixer/nUniMixer-Seq?

    \item \textbf{RQ4: Online A/B Tests.} When deployed in a real-world online system, do nUniMixer/nUniMixer-Seq improve business metrics in A/B testing?
    
\end{itemize}

\subsection{Experimental Setup}
\paragraph{Datasets and Evaluation Metrics.}
We consider four large-scale public datasets spanning short-video
recommendation, advertising, and consumer-to-consumer e-commerce:
\textbf{QK-Video}~\cite{yuan2022tenrec},
\textbf{KuaiRand}~\cite{gao2022kuairand},
\textbf{TAAC-25}~\cite{pan2026taac}, and
\textbf{MerRec}~\cite{li2024merrec}.
These datasets cover 17 prediction tasks with diverse
user behaviors and feature characteristics.
We follow the UniRank benchmark%
\footnote{\url{https://github.com/salmon1802/UniRank}}%
~\cite{li2026unirank} for preprocessing, dataset splits, and task
definitions. 
Each target interaction is paired with its preceding behavior
sequence, with the input sequence length fixed at 100 for all models. We report the area under the ROC curve (AUC) for each prediction task. Detailed dataset statistics and descriptions are provided in Appendix~\ref{sec:appendix-datasets}. Besides, we use the logged data from the real-world training dataset of \textbf{the advertising delivery scenario} and \textbf{push notification system on Kuaishou} to verify the offline and online of the performance of the nUniMixer, nUniMixer-Seq, and UI-nUniMixer-Seq. For the advertising delivery scenario on Kuaishou, we model user retention. The dataset contains over 0.7 billion user samples collected over one year, which comprises hundreds of heterogeneous features such as numerical features, ID features, cross features, and sequential features. A binary label (User Retention = 1/0) indicates whether the user returns to the short-video application on the day following the users' first activation. For Kuaishou’s push notification system, the 120 days online
streaming data generated by the system is used to model the  user click-through rate for all notifications received in one day, which contains over 0.8 billion samples and comprises hundreds of heterogeneous features and 13-domain behavioral sequences.

\paragraph{Baselines and Experimental Details.} We compare the present nUniMixer and nUniMixer-Seq architectures on the above four public datasets with the following representative SOTA frameworks: \textbf{HiFormer} \cite{gui2023hiformer}, \textbf{FAT} \cite{yan2025scaling}, \textbf{RankMixer} \cite{zhu2025rankmixer},  \textbf{TokenMixer-Large} \cite{jiang2026tokenmixer}, \textbf{MixFormer} \cite{huang2026mixformer}, \textbf{HeMix} \cite{wang2026hemix}, \textbf{Wukong} \cite{zhang2024wukong}, \textbf{EST} \cite{liu2026est},
\textbf{OneTrans} \cite{zhang2025onetrans}, and
\textbf{UniMixer} \cite{ha2026unimixerunifiedarchitecturescaling}. For experiments on public datasets, all models are trained on 16 GPUs. For the industrial experiments, training is conducted using a hybrid distributed framework with 40 GPUs. All compared models in these experiments use Adam for both dense and sparse parameters, with the same learning rate.
\subsection{Performance and Efficiency Comparison (for Q1)}
\begin{figure}[htbp]
  \centering
  \includegraphics[width=\textwidth]
    {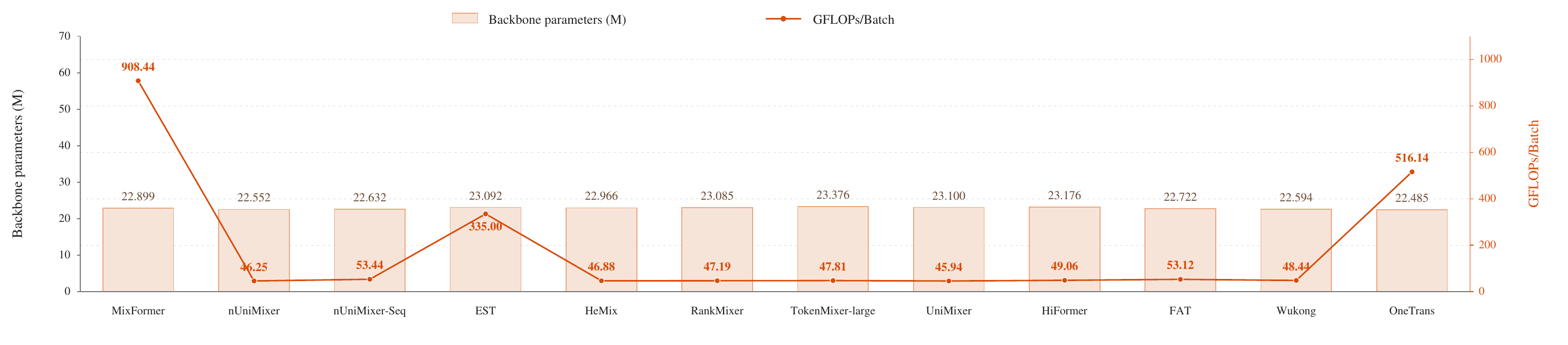}
  \caption{Backbone parameters and FLOPs per batch.}
  \label{fig:backbone-efficiency}
\end{figure}

Across the four datasets in Table \ref{tab:auc-comparison}, nUniMixer and nUniMixer-Seq achieve the highest AUC on 13 of the 17 tasks, leading on 9 and 4 tasks, respectively. HeMix ranks first on QK-Video Like and MerRec Purchase, while OneTrans ranks first on TAAC-25 Click and MerRec Checkout. Fig. \ref{fig:backbone-efficiency} compares backbone parameter counts and forward FLOPs per batch across all 12 models. Averaged over the four datasets, nUniMixer requires 46.25 GFLOPs per batch, within the range of 45.94–47.81 GFLOPs for UniMixer, HeMix, RankMixer, and TokenMixer-Large. Among models that jointly capture sequential behaviors and non-sequential features, nUniMixer-Seq requires 53.44 GFLOPs per batch, compared with 335.00 for EST, 516.14 for OneTrans, and 908.44 for MixFormer. nUniMixer-Seq achieves higher AUC than both EST and MixFormer on 9 of the 17 tasks and outperforms all three baselines on 8 of the 17.

\begin{table}[htbp]
  \centering
  \caption{AUC comparison across public datasets and recommendation tasks.}
  \label{tab:auc-comparison}
  \renewcommand{\arraystretch}{1.18}
  \setlength{\tabcolsep}{4.5pt}
  \begin{threeparttable}
  \resizebox{\textwidth}{!}{%
  \begin{tabular}{@{} l l c >{\columncolor{uniorange}}c >{\columncolor{uniorange}}c *{9}{c} @{}}
    \toprule
    \rowcolor{headergray}
    \textbf{Dataset} & \textbf{Task} &
    \textbf{MixFormer} & \textbf{nUniMixer} &
    \textbf{nUniMixer-Seq} &
    \textbf{EST} & \textbf{HeMix} & \textbf{RankMixer} &
    \textbf{TokenMixer-large} & \textbf{UniMixer} &
    \textbf{HiFormer} & \textbf{FAT} & \textbf{Wukong} & \textbf{OneTrans} \\
    \midrule

    \textbf{QK-Video}
    & Click & 0.932582 & \second{0.935366} & \best{0.935591} & 0.933358 & 0.934981 & 0.931589 & 0.932919 & 0.930958 & 0.931202 & 0.924826 & 0.927148 & 0.934513 \\
    & Follow & 0.916054 & 0.917581 & \best{0.922758} & 0.921182 & 0.920720 & 0.914787 & \second{0.922732} & 0.906179 & 0.919951 & 0.912356 & 0.914403 & 0.920274 \\
    & Like & 0.947029 & 0.947577 & 0.948143 & 0.947998 & \best{0.948230} & 0.942898 & 0.947305 & 0.942618 & 0.946769 & 0.938169 & 0.940434 & \second{0.948176} \\
    & Share & 0.932932 & 0.933608 & \best{0.935811} & 0.934420 & \second{0.935523} & 0.931509 & 0.934774 & 0.928644 & 0.934805 & 0.929962 & 0.932157 & 0.934603 \\
    \midrule

    \textbf{KuaiRand}
    & Click & 0.780522 & \best{0.797908} & 0.790393 & 0.785931 & 0.775011 & 0.783408 & 0.781196 & \second{0.792791} & 0.782412 & 0.783387 & 0.787195 & 0.788713 \\
    & Follow & 0.879574 & \best{0.890201} & 0.883360 & \second{0.886958} & 0.883650 & 0.875754 & 0.884632 & 0.855276 & 0.877012 & 0.881563 & 0.874468 & 0.883468 \\
    & Like & 0.925352 & \best{0.929175} & 0.926603 & 0.927719 & 0.924652 & 0.923723 & \second{0.928792} & 0.919810 & 0.919061 & 0.925443 & 0.923497 & 0.925234 \\
    & Comment & 0.891625 & \best{0.899811} & 0.893061 & 0.898826 & 0.896029 & 0.885444 & \second{0.899287} & 0.821104 & 0.884277 & 0.893946 & 0.883542 & 0.891900 \\
    & Forward & 0.869092 & \best{0.875404} & 0.845739 & \second{0.871825} & 0.863437 & 0.856738 & 0.869591 & 0.781849 & 0.858521 & 0.867621 & 0.859220 & 0.862284 \\
    & Long View & 0.798468 & \best{0.814671} & 0.809669 & 0.804861 & 0.787702 & 0.801161 & 0.798564 & \second{0.810315} & 0.799018 & 0.799759 & 0.805084 & 0.805659 \\
    \midrule

    \textbf{TAAC-25}
    & Click & 0.833187 & 0.835610 & 0.835851 & \second{0.840549} & 0.820659 & 0.822438 & 0.822636 & 0.834278 & 0.829722 & 0.821766 & 0.802783 & \best{0.841375} \\
    & Conversion & 0.882583 & 0.884680 & \best{0.889853} & 0.884788 & 0.873955 & 0.877608 & 0.876302 & 0.881165 & 0.878197 & 0.875700 & 0.864825 & \second{0.888897} \\
    \midrule

    \textbf{MerRec}
    & Like & 0.743348 & \best{0.766367} & 0.759208 & 0.755233 & 0.748651 & 0.750709 & 0.747282 & \second{0.763346} & 0.743716 & 0.747858 & 0.746736 & 0.754275 \\
    & Cart & 0.808717 & \best{0.821657} & \second{0.821656} & 0.817183 & 0.813425 & 0.795123 & 0.807698 & 0.811057 & 0.805118 & 0.808249 & 0.796844 & 0.813540 \\
    & Offer & 0.761473 & \best{0.781012} & 0.768258 & \second{0.780215} & 0.768980 & 0.744636 & 0.773312 & 0.732783 & 0.767875 & 0.764098 & 0.742982 & 0.765672 \\
    & Checkout & 0.847933 & 0.849363 & 0.846970 & 0.856252 & \second{0.861864} & 0.849266 & 0.839804 & 0.820631 & 0.838173 & 0.841434 & 0.809169 & \best{0.863062} \\
    & Purchase & 0.847209 & 0.848425 & 0.850073 & 0.859364 & \best{0.865186} & 0.850211 & 0.841531 & 0.818839 & 0.838400 & 0.850392 & 0.814817 & \second{0.862124} \\

    \bottomrule
  \end{tabular}%
  }
  \begin{tablenotes}[flushleft]
    \footnotesize
    \item Bold and underlined values indicate the highest and
    second-highest AUC in each row.
  \end{tablenotes}
  \end{threeparttable}
\end{table}

For the real-world training dataset of the advertising delivery scenario, the SOTA models are used to compare with nUniMixer to explore their scaling laws. The heterogeneous attention architecture serves as the reference model. The main performance results of our models and the SOTA models are provided in Table \ref{tab:performance}. It can be observed that, under smaller parameter budgets and computational costs, the nUniMixer architecture significantly outperforms other SOTA models across multiple metrics. In the push notification scenario, 13-domain behavioral sequences are available. The base of this scenario is TokenMixer-Large. Under the comparable computational cost constraint, nUniMixer, nUniMixer-Seq, and UI-nUniMixer-Seq are compared with the baseline model. The experimental results are provided in Table \ref{tab:performance}. It can be observed that the performance of nUniMixer, nUniMixer-Seq, and UI-nUniMixer-Seq outperform the TokenMixer-Large model across all CTR prediction tasks. Note that UI-nUniMixer-Seq uses the same configuration as nUniMixer-Seq. Although UI-nUniMixer-Seq shows a slight performance degradation compared with nUniMixer-Seq, it achieves \textbf{45\%} higher Queries Per Second (QPS) per machine during online inference serving.
\begin{table}[ht]
\centering
\scriptsize
\caption{Performance and efficiency of \textbf{nUniMixer} and \textbf{nUniMixer-Seq} in ad serving scenarios and push notification system on Kuaishou, respectively.}
\label{tab:performance}
\resizebox{\linewidth}{!}{
\begin{tabular}{lcccccc}
\toprule
\multicolumn{7}{c}{\textbf{Advertising Delivery Scenario}}\\
\midrule
\multirow{2}{*}{\textbf{Model}} 
& \multicolumn{4}{c}{\textbf{User Retention}} 
& \multicolumn{2}{c}{\textbf{Efficiency}} \\
\cmidrule(lr){2-3} \cmidrule(lr){4-5} \cmidrule(lr){6-7}
& AUC$\uparrow$ & $\Delta$AUC$\uparrow$ & UAUC$\uparrow$ & $\Delta$UAUC$\uparrow$ & {Params} & {FLOPs/Batch} \\
\midrule
Heterogeneous Attention \cite{gui2023hiformer} & 0.744577 & -- & 0.733829 & -- & 132.7M & 1.68T \\
\midrule
HiFormer \cite{gui2023hiformer} & 0.741685 & -0.2892\% & 0.731086 & -0.2743\% & 107.5M & 1.37T \\
Wukong \cite{zhang2024wukong} & 0.744477 & -0.0100\% & 0.733849 & 0.0020\% & 107.1M & 1.40T \\
FAT \cite{yan2025scaling} &0.744883 & 0.0306\% &0.734280 & 0.0451\%& 138.4M & 1.83T \\
RankMixer \cite{zhu2025rankmixer} &0.749329 & 0.4752\%&0.738938 & 0.5109\% & 135.5M & 1.68T \\
TokenMixer-Large \cite{jiang2026tokenmixer} & 0.748410 & 0.3833\%& 0.737940 & 0.4111\% & 103.3M & 1.27T \\
UniMixer~\cite{ha2026unimixerunifiedarchitecturescaling} &{0.751121}  & {0.6544\%} &{0.740739} &{0.6910\%}& 42.4M & 2.17T \\
\midrule
\textbf{nUniMixer-2-Blocks (Ours)} & \underline{0.752018}  & \underline{0.7441\%} &\underline{0.741002} &\underline{0.7173\%}& 51.8M & 0.76T \\
\textbf{nUniMixer-4-Blocks (Ours)} & \textbf{0.754199}  & \textbf{0.9622\%} &\textbf{0.743929} & \textbf{1.010\%}& 103.2M & 1.51T \\
\bottomrule
\toprule
\multicolumn{7}{c}{\textbf{Push Notification Scenario}}\\
\midrule
\multirow{2}{*}{\textbf{Model}} 
& \multicolumn{2}{c}{\textbf{Kuaishou CTR}} 
& \multicolumn{2}{c}{\textbf{Kuaishou Lite CTR}} 
& \multicolumn{2}{c}{\textbf{Efficiency}} \\
\cmidrule(lr){2-3} \cmidrule(lr){4-5} \cmidrule(lr){6-7}
& AUC$\uparrow$ & $\Delta$AUC$\uparrow$ & AUC$\uparrow$ & $\Delta$AUC$\uparrow$ & {Params} & {FLOPs/Batch} \\
\midrule
TokenMixer-Large \cite{jiang2026tokenmixer} & 0.85029  & -- & 0.86141  & -- & 24.0M & 2.37T \\
\midrule
\textbf{nUniMixer (Ours)} & \underline{0.85066}  & \underline{0.037\%} &0.86185 &0.044\%& 40.5M & 2.51T \\
\textbf{UI-nUniMixer-Seq (Ours)} & 0.85031  & 0.002\% & \underline{0.86210} & \underline{0.069\%}& 35.8M & 2.21T \\
\textbf{nUniMixer-Seq (Ours)} & \textbf{0.85090}  & \textbf{0.061\%} &\textbf{0.86270} & \textbf{0.129\%}& 36.8M & 2.34T \\
\bottomrule
\end{tabular}}
\end{table}

\subsection{Scaling Laws for Ranking Models (for Q2)}
\begin{figure}[ht]
\begin{center}
\centerline{\includegraphics[width=0.9\columnwidth]{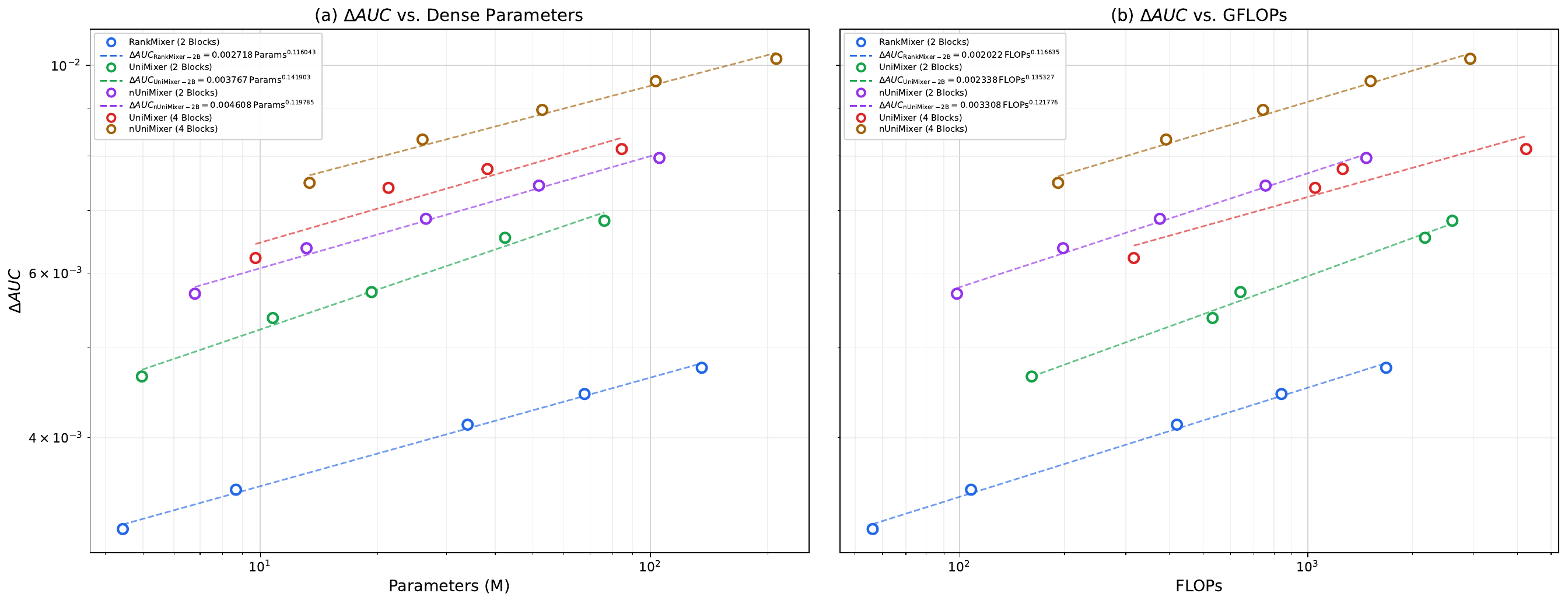}}
\caption{The scaling laws between $\Delta$AUC and Parameters/FLOPs for UniMixer/nUniMixer-2-Blocks, UniMixer/nUniMixer-4-Blocks, and RankMixer architectures in the advertising delivery scenario. The x-axis is presented on a logarithmic scale.}
\label{ScalingCurves}
\end{center}
\end{figure}

As shown in Table \ref{tab:performance}, in the advertising delivery scenario, the performance of RankMixer and UniMixer outperforms all other SOTA models except nUniMixer. Therefore, we select RankMixer and UniMixer together with nUniMixer for a scaling laws comparison. All models are trained on the same dataset with consistent hyperparameters. Their scaling curves and scaling laws with respect to parameters and FLOPs are given in Fig. \ref{ScalingCurves}. As observed, the AUC gains over the reference model exhibit approximate power-law trends as the parameter count or FLOPs increase over the evaluated range. Among two constants in the scaling laws given in Fig. \ref{ScalingCurves},  UniMixer achieves the largest scaling exponent across parameters and FLOPs while nUniMixer achieves the largest scaling coefficient across parameters and FLOPs. 

\subsection{Ablation Studies (for Q3)}
\begin{table}[ht]
\centering
\footnotesize
\caption{Ablation on components of nUniMixer in the advertising delivery scenario.}
\label{tab:ablation}
\resizebox{\linewidth}{!}{
\begin{tabular}{lcccccc}
\toprule
\multirow{2}{*}{\textbf{Setting}}
& \multicolumn{4}{c}{\textbf{User Retention}}
& \multicolumn{2}{c}{\textbf{Efficiency}} \\
\cmidrule(lr){2-5} \cmidrule(lr){6-7}
& AUC$\uparrow$ & $\Delta$AUC$\uparrow$
& UAUC$\uparrow$ & $\Delta$UAUC$\uparrow$
& Params & FLOPs/Batch \\
\midrule
\textbf{nUniMixer}
& 0.750446 & --
& 0.739548 & --
& 6.8M & 0.098T \\

$\text{DAHM}\to\text{Fixed TokenMixer}$
& 0.747131 & $-0.3315\%$
& 0.736789 & $-0.2759\%$
& 6.5M & 0.082T \\

w/o DAHM ($\text{DAHM}\to\text{UniMixing}$)
& 0.749208 & $-0.1238\%$
& 0.738946 & $-0.0602\%$
& 7.8M & 0.098T \\

w/o BallNorm in nDAHM
& 0.749255 & $-0.1191\%$
& 0.738954 & $-0.0594\%$
& 6.8M & 0.098T \\

w/o BallNorm in pertoken SwiGLU
& 0.747673 & $-0.2773\%$
& 0.737226 & $-0.2322\%$
& 6.8M & 0.098T \\

learnable residual update $\to$ RMSNorm
& 0.750169 & $-0.0277\%$
& 0.739900 & $+0.0352\%$
& 6.8M & 0.098T \\
\bottomrule
\end{tabular}}
\end{table}
\begin{table}[ht]
\footnotesize
\centering
\caption{Effects of the block number in RankMixer/UniMixer/nUniMixer.}
\label{tab:UniMixing_Lite}
\resizebox{\linewidth}{!}{
\begin{tabular}{lccccccc}
\toprule
\multirow{2}{*}{\textbf{Model}} 
&\multirow{2}{*}{\textbf{Block Number}} 
& \multicolumn{4}{c}{\textbf{User Retention}} 
& \multicolumn{2}{c}{\textbf{Efficiency}} \\
\cmidrule(lr){3-6} \cmidrule(lr){7-8}
& & AUC$\uparrow$ & $\Delta$AUC$\uparrow$ & UAUC$\uparrow$ & $\Delta$UAUC$\uparrow$ & {Params} & {FLOPs/Batch} \\
\midrule
RankMixer &2   &0.747772 & -- &0.737322  & -- & 4.4375M & 0.056T \\
RankMixer &4  &0.746706 & -0.1066\% &0.736018  & -0.1304\% & 8.6575M & 0.108T \\
\midrule
UniMixer &2  &0.749228 & -- & 0.738776 & -- & 4.9675M & 0.161T \\
UniMixer &4 &0.750803 & 0.1575\% &0.740594 & 0.1818\% & 9.715M & 0.316T \\
UniMixer &8 &0.750875 & 0.1647\% &0.740602 & 0.1826\% & 19.2125M & 0.629T \\
\midrule
\textbf{nUniMixer} &2 &0.750446 & -- &0.739548  & -- & 6.8M & 0.098T \\
\textbf{nUniMixer} &4 &0.752068 & 0.1622\% &0.742135 & 0.2587\% & 13.4M & 0.191T \\
\textbf{nUniMixer} &8 &0.753193 & 0.2747\% &0.743171 & 0.3623\% & 20.1M & 0.284T \\
\bottomrule
\end{tabular}}
\end{table}
\begin{table}[ht]
\centering
\scriptsize
\caption{Ablation on the behavior sequences of nUniMixer-Seq in the push notification scenario}
\label{tab:ab_sequence}
\resizebox{\linewidth}{!}{
\begin{tabular}{lccccccc}
\toprule
\multirow{2}{*}{\textbf{Model}} 
& \multirow{2}{*}{\textbf{Sequence Length}} 
& \multicolumn{2}{c}{\textbf{Kuaishou CTR}} 
& \multicolumn{2}{c}{\textbf{Kuaishou Lite CTR}} 
& \multicolumn{2}{c}{\textbf{Efficiency}} \\
\cmidrule(lr){3-4} \cmidrule(lr){5-6} \cmidrule(lr){7-8}
& & AUC$\uparrow$ & $\Delta$AUC$\uparrow$ & AUC$\uparrow$ & $\Delta$AUC$\uparrow$ & {Params} & {FLOPs/Batch} \\
\midrule
TokenMixer-Large \cite{jiang2026tokenmixer} & 365 & 0.85029  & -- & 0.86141  & -- & 24.0M & 2.37T \\
\midrule
\textbf{nUniMixer-Seq} & 156 & 0.85090  & 0.061\% &0.86270 & 0.129\% & 36.8M & 2.34T \\
\textbf{nUniMixer-Seq} & 221 & 0.85123  & 0.094\% &0.86297  & 0.156\% & 38.0M & 2.48T \\
\textbf{nUniMixer-Seq} & 365 & 0.85189   & 0.160\% &0.86321  & 0.18\% & 39.1M & 2.61T \\
\bottomrule
\end{tabular}}
\end{table}

To explore the contribution of each module in nUniMixer to AUC gains, we conduct ablation studies on various nUniMixer variants. All variants are trained under similar settings. The results are shown in Table \ref{tab:ablation}, which illustrates that removing any module or violating any normalization operations leads to performance degradation, the pertoken SwiGLU with BallNorm and the DAHM module having the significant impact on overall performance. Besides, according to Table \ref{tab:UniMixing_Lite}, it can be observed that as the depth of UniMixer and nUniMixer increases, the developed model continues to exhibit a clear scaling-up trend. The scaling curves of UniMixer and nUniMixer with 2 blocks and 4 blocks are shown in Fig. \ref{ScalingCurves}, which implies that scaling along depth is more efficient than scaling along width. In addition, for nUniMixer-Seq,  we further explore the performance effect of the raw sequence length. The performance of nUniMixer-Seq with different raw sequence length are given in Table \ref{tab:ab_sequence}. As the raw sequence length increases, nUniMixer-Seq exhibits a clear scaling-up trend in performance. Notably, compared with TokenMixer-Large nUniMixer-Seq remains competitive even with shorter input sequences.

\subsection{Online Results (for Q4)}
To verify the online performance of the proposed UniMixer-V2 architectures, we have deployed nUniMixer in the \textbf{advertising delivery scenario}. In the online A/B test, the control group is served by UniMixer. 5.48\% of traffic assigned to UniMixer with more than 5500 Queries Per Second. We measure user engagement using the Cumulative Active Days (CAD) over a 30-day observation window, excluding the installation day (day 0). During the A/B testing period (9 days), there were no other product or delivery changes. In the advertising delivery scenario, \textbf{CAD of D1-D30 increased $\best{4.775\%}$ without requiring additional GPUs for inference}. Till now, nUniMixer has been fully deployed and is serving across multiple advertising delivery scenarios. 
In the \textbf{push notification scenario}, the nUniMixer-Seq model is deployed to verify its online performance. In the online A/B test, the control group is served by TokenMixer-Large. 5.88\% of the traffic was assigned to nUniMixer-Seq. During the A/B testing period (10 days), there were no other product or delivery changes and \textbf{nUniMixer-Seq increases daily active users (DAU) by \textbf{+0.063\%}, with inference resource consumption increasing by only 9\%.} nUniMixer-Seq has been fully deployed and is serving the push notification scenario. 

\section{Related Work}
\label{relatedwork}
Research on scaling ranking models in industrial recommender systems focuses on how to model feature interactions efficiently, how to achieve the joint scaling of behavior sequence modeling and feature interaction, and how to reuse computation across candidates, requests, and ranking stages.

\paragraph{Scalable Interaction Backbones.}
Ranking models capture feature interactions through explicit feature crosses, attention, or token mixing. \emph{Attention-based} models learn input-dependent feature interactions. AutoInt~\cite{song2019autoint} uses stacked self-attention to capture higher-order interactions. To handle feature heterogeneity, HiFormer~\cite{gui2023hiformer} introduces heterogeneous self-attention, FAT~\cite{yan2025scaling} adds field-pair modulation, and HHFT~\cite{yu2025hhft} combines block-specific projections with HiFormer layers. For behavior sequences, HSTU~\cite{10.5555/3692070.3694484} replaces softmax with pointwise SiLU activation. ULTRA-HSTU~\cite{ding2026bending} further introduces semi-local sparse attention to reduce attention cost from quadratic to linear in sequence length. \emph{TokenMixer-based} models directly mix features across tokens. RankMixer~\cite{zhu2025rankmixer} uses a fixed mixing rule, while TokenMixer-Large~\cite{jiang2026tokenmixer} restores the token layout after mixing for residual addition. UniMixer~\cite{ha2026unimixerunifiedarchitecturescaling} makes the mixing pattern learnable and decouples the head count from the token count. HeMix~\cite{wang2026hemix} combines interest extraction through dynamic and fixed queries with heterogeneous feature mixing. These methods explore both fixed and learnable mixing patterns for feature interaction. \emph{Explicit interaction} models construct feature crosses through structured operations. FM~\cite{rendle2010factorization} models pairwise interactions, and FFM~\cite{juan2016field} uses field-aware embeddings. DeepFM~\cite{guo2017deepfm} combines FM and deep components through shared embeddings. Wukong~\cite{zhang2024wukong} scales this approach by stacking FM blocks with linear compression layers. Along a related direction, DCN~\cite{wang2017deep} and DCN-V2~\cite{wang2021dcnv2} use cross networks to learn explicit feature interactions.

\paragraph{Co-Scaling of Sequential and Non-Sequential Features.} To combine user behaviors with user, item, and contextual features, recent work studies how to scale sequence modeling and feature interaction together.
STCA~\cite{guan2025long} uses target-to-history cross-attention to process histories of up to 10K behaviors, with cost growing linearly in history length for a fixed number of targets. Beyond processing longer histories, OneTrans~\cite{zhang2025onetrans} combines sequential and non-sequential features in one token stream. MixFormer~\cite{huang2026mixformer} connects sequence modeling and feature interaction through successive blocks. EST~\cite{liu2026est} uses cross-attention between feature types and content-sparse attention within sequences. TokenFormer~\cite{zhou2026tokenformer} addresses sequential collapse propagation through layer-specific attention patterns and nonlinear interaction representations.

\paragraph{Compute Sharing for Industrial Scaling.}
Each recommendation request ranks multiple candidate items for a user. Sharing user-side computation across candidates avoids repeated processing of the same user features and behavior history.
Within a request, STCA~\cite{guan2025long} batches candidates to share history processing, while UI-MixFormer~\cite{huang2026mixformer} separates user-side computation from candidate-specific interactions. HELIX~\cite{zheng2026helix} similarly lets multiple candidates query a shared user-side KV cache. Beyond a single request, OneTrans~\cite{zhang2025onetrans} reuses cached sequence keys and values across requests. For 100K-length histories, SequenceO1~\cite{guan2026sequenceo1} combines history compression, low-rank caching, and user-level batching. OneTrans-V2~\cite{cao2026onetransv2} further extends sharing across retrieval, pre-ranking, and fine-ranking by encoding the user sequence once per request.

\section{Conclusion, Limitation, and Future Work}
In this work, we proposed UniMixer-V2 based on the advantages of UniMixer’s unified theoretical framework, which includes nUniMixer, nUniMixer-Seq, and UI-nUniMixer-Seq. Compared with UniMixer, nUniMixer eliminates the dependence of the global and local mixing matrices on sparsity and double stochasticity, and achieves the global element-wise feature mixing by the DAHM module. nUniMixer-Seq achieves the co-scaling of sequential behaviors and non-sequential
features by jointly optimizing the sequence modeling and feature interaction within a single module. Besides, the UI-nUniMixer-Seq framework is also designed to substantially reduce the computational cost, which achieves 45\% higher Queries Per Second (QPS) per machine during online inference serving. 

In addition to strong offline and online performance of the present framework, the connection of the DAHM and MHA is revealed in this paper, which provides a perspective that allows us to consider the strengths and limitations of MHA in recommendation systems through the perspective of the global element-wise feature mixing. It also provides insights into how MHA and DAHM can be leveraged to design scaling blocks for different recommendation scenarios. For different recommendation scenarios, it is difficult to provide a definitive answer as to whether global element-wise mixing is more important or whether the information captured by MHA from different representation subspaces is more valuable. Rather than claiming that one mechanism is universally superior, this work aims to provide a new perspective and a practical tool for exploring model design through controlled experiments and ablation studies. The proposed A-nDAHM represents only one of the most straightforward ways to integrate these two mechanisms. More efficient integration strategies should be designed according to the requirements of specific scenarios, taking into account factors such as the FLOPs budget, model performance, and computational efficiency.

For the scalable block design in recommendation system, the following challenges still need to be addressed:
\begin{itemize}
    \item With fixed online serving resources, developing effective computation reuse strategies to transfer the offline gains of the model scaling-up into online improvements remains a key challenge.
    \item During the model scaling-up process, there are typically multiple dimensions along which a model can be scaled up, such as the token dimension, the number of tokens, the number of layers, and the number of experts in an MoE architecture. A key question is how to evaluate these scaling dimensions and retain the modules that deliver a high return on investment (ROI).
\end{itemize}

\bibliography{conference}
\bibliographystyle{plain}

\newpage
\appendix

\section{The Equivalent Formulation of MixCross}
\label{EquivalentFormulationnUniMixerSeq}
According to the formulation of MixCross given in (\ref{Eq_5_01}) and the definition of the BallNorm operation, the equation (\ref{Eq_5_01}) can be rewritten as
\begin{equation}
\label{Eq_B_01}
\begingroup
\renewcommand{\arraystretch}{1.55}
\setlength{\dashlinedash}{4pt}
\setlength{\dashlinegap}{3pt}
\begin{aligned}
\text{MixCross}(\boldsymbol{H},\boldsymbol{S})
=&\;
\text{BallNorm}\Bigg(\left[
\begin{array}{c:c}
\boldsymbol{w}_1 & \boldsymbol{a}_1 \\
\vdots & \vdots  \\
\boldsymbol{w}_T & \boldsymbol{a}_T
\end{array}
\right]\Bigg)
\left[
\begin{array}{c}
\boldsymbol{H}\\ 
\boldsymbol{S}\tilde{W}_V,
\end{array}
\right]\\
=&\;
\left[
\begin{array}{c:c}
\frac{\boldsymbol{w}_1}{\max(1,\Vert[\boldsymbol{w}_1, \boldsymbol{a}_1]\Vert)} & \frac{\boldsymbol{a}_1}{\max(1,\Vert[\boldsymbol{w}_1, \boldsymbol{a}_1]\Vert)} \\
\vdots & \vdots \\
\frac{\boldsymbol{w}_T}{\max(1,\Vert[\boldsymbol{w}_T, \boldsymbol{a}_T]\Vert)} & \frac{\boldsymbol{a}_T}{\max(1,\Vert[\boldsymbol{w}_T, \boldsymbol{a}_T]\Vert)}
\end{array}
\right]
\left[
\begin{array}{c}
\boldsymbol{H}\\ 
\boldsymbol{S}\tilde{W}_V,
\end{array}
\right]\\
=&\;
\left[
\begin{array}{c}
\frac{\boldsymbol{w}_1}{\max(1,\Vert[\boldsymbol{w}_1, \boldsymbol{a}_1]\Vert)} \\
\vdots  \\
\frac{\boldsymbol{w}_T}{\max(1,\Vert[\boldsymbol{w}_T, \boldsymbol{a}_T]\Vert)}
\end{array}
\right]\boldsymbol{H}+
\left[
\begin{array}{c}
\frac{\boldsymbol{a}_1}{\max(1,\Vert[\boldsymbol{w}_1, \boldsymbol{a}_1]\Vert)} \\
\vdots \\
\frac{\boldsymbol{a}_T}{\max(1,\Vert[\boldsymbol{w}_T, \boldsymbol{a}_T]\Vert)}
\end{array}
\right]
\boldsymbol{S}\tilde{W}_V
,
\end{aligned}
\endgroup
\end{equation}
where 
\begin{equation}
\left[
\begin{array}{c:c}
\boldsymbol{w}_1 & \boldsymbol{a}_1 \\
\vdots & \vdots  \\
\boldsymbol{w}_T & \boldsymbol{a}_T
\end{array}
\right] =\left[
\begin{array}{c:c}
W_\text{Global}
& \text{softmax}\bigg(\frac{\bar{\boldsymbol{X}}\tilde{W}_Q(\boldsymbol{S}\tilde{W}_K)^{\mathsf{T}}}{\sqrt{d}}\bigg)
\end{array}
\right].\nonumber
\end{equation}
Note that $\Vert[\boldsymbol{w}_j, \boldsymbol{a}_j]\Vert$ in (\ref{Eq_B_01}) can be further expressed as 
\begin{equation}
\Vert[\boldsymbol{w}_j, \boldsymbol{a}_j]\Vert=\sqrt{\Vert\boldsymbol{w}_j\Vert^2+\Vert\boldsymbol{a}_j\Vert^2}.
\end{equation}
Therefore, the row-wise normalization of the global matrix and the attention weights can be computed independently. The entire computation avoids intermediate variables of sizes $[T, T+L]$ and $[T+L, D]$.

\section{Performance and Efficiency of nUniMixer and nTransformer}
\label{sec:ntransformer-comparison}

\subsection{Public Dataset Specifications.}
\label{sec:appendix-datasets}
Table~\ref{tab:datasets} summarizes the statistics of the four
public datasets. M and K denote million and thousand, respectively.
AvgL and MaxL denote the average and maximum behavior sequence
lengths before truncation.  the model input sequence length is
fixed at 100.
\begin{table}[htbp]
    \centering
    \caption{Statistics of the public datasets.}
    \label{tab:datasets}
    \small
    \setlength{\tabcolsep}{4pt}
    \begin{tabular}{@{}lrrrrrrr@{}}
        \toprule
        Dataset & Instances & Users & Items & Fields & Tasks
        & AvgL & MaxL \\
        \midrule
        QK-Video & 493.31M & 5.00M & 3.75M & 10 & 4
        & 99 & 6.01K \\
        KuaiRand & 323.46M & 27.29K & 32.04M & 40 & 6
        & 11.86K & 228.03K \\
        TAAC-25 & 757.21M & 7.71M & 15.71M & 30 & 2
        & 98 & 100 \\
        MerRec & 172.30M & 1.70M & 42.58M & 20 & 5
        & 102 & 26.58K \\
        \bottomrule
    \end{tabular}
\end{table}

\textbf{QK-Video}~\cite{yuan2022tenrec} is the short-video subset
of TenRec, collected from Tencent's QQ Kandian recommendation
platform. It contains user--video impressions with four feedback
labels: click, follow, like, and share. User and video side
information is also provided. Since timestamps are unavailable,
the original interaction order is used to construct user histories.

\textbf{KuaiRand}~\cite{gao2022kuairand} is a short-video
recommendation dataset collected from Kuaishou. It combines regular
recommendation traffic with randomly exposed videos and provides
rich user profiles, video attributes, and timestamped interactions.
We consider six prediction tasks: click, follow, like, comment,
forward, and long view. Its long user histories support the
evaluation of sequential recommendation models.

\textbf{TAAC-25}~\cite{pan2026taac} is an industrial advertising
dataset released for the Tencent Advertising Algorithm Challenge
2025. It contains anonymized user and item features and three
interaction types: exposure, click, and conversion. We consider
click and conversion prediction, with conversion events also
labeled as clicks to preserve the click--conversion relationship.

\textbf{MerRec}~\cite{li2024merrec} is a consumer-to-consumer
recommendation dataset collected from the Mercari marketplace.
Following UniRank, we use the October 2023 partition and construct
samples anchored at the first item view for each user--item pair.
Subsequent interactions provide five prediction targets: like,
cart, offer, checkout, and purchase. The dataset also includes
product attributes such as category, brand, condition, and price.

\subsection{nTransformer Architecture.}
\label{nTrans}
The nTransformer was first proposed in nGPT~\cite{loshchilov2025ngpt},
which introduces hyperspherical representation learning into the
Transformer architecture. Here, we apply this architecture to
recommendation model.

Given the input hidden states $\bar{\boldsymbol{X}}\in\mathbb{R}^{T\times D}$, the $\ell_2$ normalization is applied column-wise to the linear projection matrices $W_Q$, $W_K$, and $W_V$, which are given as
\begin{equation}
\bar W_Q=\operatorname{Norm}(W_Q),\quad
\bar W_K=\operatorname{Norm}(W_K),\quad
\bar W_V=\operatorname{Norm}(W_V).
\end{equation}
The query, key, and value are computed as follows:
\begin{equation}
\bar{\boldsymbol{Q}}= \bar{\boldsymbol{X}}\bar W_Q,\quad
\bar{\boldsymbol{K}}= \bar{\boldsymbol{X}}\bar W_K,\quad
\bar{\boldsymbol{V}}= \bar{\boldsymbol{X}}\bar W_V.
\end{equation}
Then $\bar{\boldsymbol{Q}}$, $\bar{\boldsymbol{K}}$, and $\bar{\boldsymbol{V}}$ are sliced into $N_h$ heads and each head is normalized for the following MHA computation:
\begin{equation}
\begin{aligned}
\tilde{\boldsymbol{Q}}=&\left[
\begin{array}{ccc}
\text{Norm}(\bar{\boldsymbol{Q}}_1)\odot\boldsymbol{s}_1^{QK},\dotsc,\text{Norm}(\bar{\boldsymbol{Q}}_{N_\text{h}})\odot\boldsymbol{s}_{N_\text{h}}^{QK}
\end{array}
\right],\\
\tilde{\boldsymbol{K}}=&\left[
\begin{array}{ccc}
\text{Norm}(\bar{\boldsymbol{K}}_1)\odot\boldsymbol{s}_1^{QK},\dotsc,
\text{Norm}(\bar{\boldsymbol{K}}_{N_\text{h}})\odot\boldsymbol{s}_{N_\text{h}}^{QK}
\end{array}
\right],\\
\bar{\boldsymbol{V}}=&\left[
\begin{array}{ccc}
\bar{\boldsymbol{V}}_1,
\dotsc,
\bar{\boldsymbol{V}}_{N_\text{h}}
\end{array}
\right],\\
\tilde{\boldsymbol{O}}_h=&\boldsymbol{A}_h\bar{\boldsymbol{V}}_h=\text{softmax}\bigg(\tilde{\boldsymbol{Q}}_h\tilde{\boldsymbol{K}}^\mathsf{T}_h\sqrt{d_\text{a}/N_\text{h}}\bigg)\bar{\boldsymbol{V}}_h,\\
\tilde{\boldsymbol{O}}=&\left[
\begin{array}{ccc}
\tilde{\boldsymbol{O}}_1,\dotsc,\tilde{\boldsymbol{O}}_{N_\text{h}}
\end{array}
\right],
\end{aligned}
\end{equation}
where $\boldsymbol{s}_j^{QK}$ is a vector of trainable scaling factors for the $j$-th head, and $\odot$ denotes element-wise
multiplication.
The computation flow after the normalized multi-head attention, including residual updates, the feed-forward network, and so on, is summarized in Table \ref{Tab_0301}.

\subsection{Experimental Setup and Results of nTransformer, nUniMixer, and A-nDAHM.}
\label{setup_results}
\begin{table}[htbp]
  \centering
  \caption{Performance and efficiency comparison of nTransformer,
  nUniMixer, and A-DAHM.}
  \label{tab:normalized-comparison}
  \small
  \renewcommand{\arraystretch}{1.12}
  \setlength{\tabcolsep}{8pt}

  \begin{tabular}{@{} llccc @{}}
    \toprule
    \textbf{Dataset} & \textbf{Task / Metric}
    & \textbf{nTransformer} & \textbf{nUniMixer}
    & \textbf{A-nDAHM} \\
    \midrule

    QK-Video
    & Click
    & \underline{0.935067} & \best{0.935366} & 0.934405 \\
    & Follow
    & 0.916570 & \underline{0.917581} & \best{0.920308} \\
    & Like
    & 0.946877 & \underline{0.947577} & \best{0.947619} \\
    & Share
    & 0.932459 & \underline{0.933608} & \best{0.933905} \\
    \midrule

    KuaiRand
    & Click
    & \underline{0.797774} & \best{0.797908} & 0.796826 \\
    & Follow
    & 0.884446 & \best{0.890201} & \underline{0.888888} \\
    & Like
    & 0.928529 & \best{0.929175} & \underline{0.928625} \\
    & Comment
    & \underline{0.896915} & \best{0.899811} & 0.896267 \\
    & Forward
    & 0.867448 & \best{0.875404} & \underline{0.868671} \\
    & Long View
    & \underline{0.814603} & \best{0.814671} & 0.813414 \\
    \midrule

    TAAC-25
    & Click
    & 0.829331 & \best{0.835610} & \underline{0.829517} \\
    & Conversion
    & 0.880783 & \best{0.884680} & \underline{0.881945} \\
    \midrule

    MerRec
    & Like
    & \best{0.768740} & \underline{0.766367} & 0.765903 \\
    & Cart
    & \best{0.822603} & \underline{0.821657} & 0.821619 \\
    & Offer
    & \underline{0.780208} & \best{0.781012} & 0.773829 \\
    & Checkout
    & 0.847824 & \underline{0.849363} & \best{0.850856} \\
    & Purchase
    & 0.847293 & \underline{0.848425} & \best{0.850297} \\
    \midrule

    Efficiency
    & Params (M)
    & 22.030 & 22.552 & 23.606 \\
    & GFLOPs/Batch
    & 64.375 & 46.250 & 58.158 \\

    \bottomrule
  \end{tabular}

  \par\smallskip
  \begin{minipage}{0.9\textwidth}
    \footnotesize
    All task results are AUC (higher is better).
    Efficiency is measured by the backbone’s parameter count and FLOPs;
    Bold values indicate the better result in each row.
  \end{minipage}
\end{table}

In this subsection, we compare the performance and computational efficiency of nTransformer, nUniMixer, and A-nDAHM to explore the effects of global element-wise mixing and MHA. We use the same parameter settings for nTransformer and nUniMixer. Both models also use the same input features, tokenization scheme, token-wise SwiGLU feed-forward networks, and multi-task tower architecture. To evaluate A-nDAHM, we replace the nDAHM module in nUniMixer with A-nDAHM and keep the rest of the architecture unchanged. The experimental results across four public datasets are provided in Table \ref{tab:normalized-comparison}. It is observed that nUniMixer with nDAHM achieves highest AUC on 10 of the 17 prediction tasks while nUniMixer with A-nDAHM achieves highest AUC on 5 of the 17 prediction tasks. Note that the FLOPs of the nTransformer are 1.39 times those of the nUniMixer with nDAHM. On the other hand, introducing the sample-wise attention weights used in MHA into nDAHM can improve the performance of MHA to some extent, even enabling it to outperform the original nDAHM on certain tasks.

\subsection{Parallel and Serial Architectures for nUniMixer-Seq}
\label{app:seq-serial-comparison}

In the parallel architecture, the feature mixer operates on the input
tokens while cross-attention uses the same tokens to query the behavior
sequence. In the serial architecture, the mixed tokens serve as the
queries. Both architectures add the retrieved sequence representation
to the mixed tokens. The parallel architecture achieves higher test AUC
on 12 of 17 tasks and higher macro AUC on KuaiRand, TAAC-25, and
MerRec. 

\begin{table}[htbp]
  \centering
  \caption{Parallel and serial nUniMixer-Seq on four public datasets.}
  \label{tab:seq-serial-comparison}
  \small
  \renewcommand{\arraystretch}{1.12}
  \setlength{\tabcolsep}{8pt}

  \begin{tabular}{@{}llcc@{}}
    \toprule
    \textbf{Dataset} & \textbf{Task / Metric}
    & \textbf{nUniMixer-Seq (Parallel)} & \textbf{nUniMixer-Seq (Serial)} \\
    \midrule

    QK-Video
    & Click     & \textbf{0.935591} & 0.934518 \\
    & Follow    & 0.922758 & \textbf{0.924315} \\
    & Like      & 0.948143 & \textbf{0.949569} \\
    & Share     & 0.935811 & \textbf{0.936567} \\
    \midrule

    KuaiRand
    & Click     & \textbf{0.790393} & 0.765456 \\
    & Follow    & \textbf{0.883360} & 0.880946 \\
    & Like      & \textbf{0.926603} & 0.919482 \\
    & Comment   & \textbf{0.893061} & 0.879105 \\
    & Forward   & 0.845739 & \textbf{0.853766} \\
    & Long View & \textbf{0.809669} & 0.783948 \\
    \midrule

    TAAC-25
    & Click      & \textbf{0.835851} & 0.830023 \\
    & Conversion & \textbf{0.889853} & 0.882100 \\
    \midrule

    MerRec
    & Like     & \textbf{0.759208} & 0.749127 \\
    & Cart     & \textbf{0.821656} & 0.815442 \\
    & Offer    & \textbf{0.768258} & 0.766805 \\
    & Checkout & 0.846970 & \textbf{0.849368} \\
    & Purchase & \textbf{0.850073} & 0.849791 \\
    \bottomrule
  \end{tabular}

  \par\smallskip
  \begin{minipage}{0.9\linewidth}
    \footnotesize
    Bold indicates the higher value in each row.
  \end{minipage}
\end{table}

\end{document}